\pdfoutput=1
\documentclass[twocolumn,
               nofootinbib,
               prd,
               superscriptaddress,
               10pt,
               aps]{revtex4-2}

\usepackage{amsmath,amssymb,amsfonts}
\usepackage{graphicx}
\usepackage[dvipsnames]{xcolor}
\usepackage{hyperref}
\hypersetup{colorlinks=true, citecolor=MidnightBlue,linkcolor=CornflowerBlue, urlcolor=CornflowerBlue, linktocpage=true}

\begin{document}

\title{Pathologies of massless self-interacting vectors}

\begin{abstract}
Self-interacting vector fields are known to suffer from loss of hyperbolicity. It has been suggested that the massless limit of a self-interacting vector with a quartic potential is an exception, since its effective metric appears to be field independent. We revisit this claim, and study the massless limit of both the quartic potential and the cubic derivative self interaction of generalized Proca theories. Using a St\"uckelberg type of decomposition, we show that, in the case of the quartic potential, null configurations of the vector are genuine singularities of the emergent geometry rather than an artifact of the formulation. For the cubic derivative self interaction the situation is worse, since in 1+1 dimensions the field equations are non-hyperbolic for any initial data. This does not carry over to 1+3 dimensions, but the small-amplitude limit is still degenerate. In both theories, the absence of the mass term removes the only ordinary kinetic term of the longitudinal mode, leaving no small-amplitude regime in which the dynamics is linear. Hence, these theories cannot serve as effective field theories around the trivial vacuum, which suggests that a nonzero mass term is necessary for a sensible effective description.
\end{abstract}

\author{Jitesh Singh}
\email{jiteshiiserb@gmail.com}
\affiliation{Department of Physics, Indian Institute of Science Education and Research Bhopal,\\
Bhopal Bypass Road, Bhopal, 462066, India}

\author{K{\i}van\c{c} \.I. \"Unl\"ut\"urk}
\email{kivanc.unluturk@tau.edu.tr}
\affiliation{Department of Electrical and Electronics Engineering, Turkish-German University, 34820 Beykoz, \.{I}stanbul, Turkey}

\date{\today}
\maketitle

\section{Introduction}
\label{sec:intro}

Modified theories of gravity, most of which add new fields to the gravitational sector, provide a framework for testing general relativity (GR) against well-defined alternatives. Scalar fields are the most widely studied such additions \cite{Damour:1993hw, Fujii:2003pa, Kobayashi:2019hrl, Doneva:2022ewd}, but vector fields have attracted growing attention \cite{Jacobson:2000xp, Heisenberg:2014rta, Tasinato:2014eka, Sanchis-Gual:2019ljs, CalderonBustillo:2020fyi, DeFelice:2016yws}. Since such theories are increasingly confronted with gravitational-wave observations and studied through numerical simulations of strong-field dynamics, it is essential to know whether their time evolution is well defined.

A body of recent works has shown that in some of the simplest vector field theories, time evolution becomes ill-posed in a phenomenon called loss of hyperbolicity \cite{Garcia-Saenz:2021uyv, Silva:2021jya, Demirboga:2021nrc, Clough:2022ygm, Mou:2022hqb, Coates:2022qia, Barausse:2022rvg, Unluturk:2023qgk, Coates:2023dmz}. In these theories, the principal part of the field equations is governed by an effective metric that depends on the field (and possibly on its derivatives). Where this metric ceases to be Lorentzian, perturbations of arbitrarily high frequency grow arbitrarily fast, the initial value problem becomes ill-posed, and numerical evolutions become meaningless. Although this problem arises for generic couplings, recent studies have argued \cite{Rubio:2024ryv, BanerjeeSingh2025} for exceptional cases in which the time evolution of vector fields remains well posed indefinitely. Such cases are of particular interest for theory building, since understanding why they behave better than the generic case can offer guidance for constructing more physically viable models.

One such exceptional case was proposed to be the massless limit of the self interaction potential. This limit is of interest in its own right, since, e.g., many vector field models of the dark matter involve very small masses \cite{CalderonBustillo:2020fyi, LIGOScientific:2021ffg}, and it is natural to ask whether the limit $m \to 0$ is smooth. In the massive theory, the effective metric degenerates where $\lambda X^2=-m^2/3$~\cite{Coates:2022qia}, so, as the mass decreases, the pathological region in the field space shrinks toward $X^2=0$. Banerjee and one of us \cite{BanerjeeSingh2025} studied the strictly massless theory, where an effective metric was obtained with the determinant $3g$, $g$ being the determinant of the spacetime metric. Since this determinant is field independent, it looks as if the massless theory is well posed, even though its massive counterpart is pathological.

This conclusion was questioned in \textcite{Ramazanoglu:2026zmc}. The formulation of the field equations in \textcite{BanerjeeSingh2025} contains terms that diverge as $X^2 \to 0$. The equations can also be formulated in a way that does not involve diverging terms, but then the effective metric degenerates at $X^2 = 0$. Therefore, it looks like the singularity is moved to another part rather than removed, but whether the theory became genuinely singular there, or the fate of the singularity, was not settled.

In this paper, we shall first examine the issue with the massless limit of the self interaction potential in detail. We shall use the fact that the longitudinal sector of this theory is connected to \textit{k}-essence type of theories \cite{Armendariz-Picon:2000nqq, Armendariz-Picon:2000ulo} to clarify the origin of the singular behavior at $X^2=0$. We find that it is a genuine feature of the theory rather than an artifact of its formulation and it corresponds to a known type of singularity of the emergent geometry of \textit{k}-essence theories.

The issues with the massless limit of self interaction potentials naturally bring the question whether the massless limit of generalized Proca theories has similar problems. We therefore examine the cubic derivative-self-interacting theory as well, which is one of the simplest members of the generalized Proca framework~\cite{Tasinato:2014eka, Heisenberg:2014rta, Allys:2015sht, BeltranJimenez:2016rff}, whose hyperbolicity behavior in the massive case was shown to be similar to the self interaction potential case in that the equations lose hyperbolicity dynamically, albeit with certain differences that appear due to the derivative nature of the self interaction \cite{Unluturk:2023qgk}. Analogous to the connection of the self interaction potential to \textit{k}-essence theories, in the generalized Proca theory the longitudinal mode is controlled by a Galileon Lagrangian \cite{Nicolis2009, Deffayet2009}. We show that in 1+1 dimensions the massless theory is not hyperbolic for any initial data. This changes in 1+3 dimensions where the effective metric can be made healthy, but the theory still suffers from ill-posedness, especially in the low-amplitude limit.

Both theories share a feature that underlies these results. In the massive theories, the effective metric contains a field-independent part proportional to $m^2$, so that sufficiently small fields propagate as in the Proca theory. At $m=0$ this part is absent, and there is no small-amplitude regime in which the dynamics becomes linear. We trace this back to the longitudinal mode, which becomes a physical degree of freedom once the gauge symmetry of the Maxwell term is broken, but which receives an ordinary kinetic term only from the mass term. This has direct consequences when these theories are viewed as \emph{effective field theories} (EFTs). Loss of hyperbolicity in an EFT need not signal a breakdown of physics, as long as it occurs only outside the regime of validity of the effective description, where the underlying fundamental theory takes over, which is hyperbolic \cite{Aoki:2022woy, Coates:2023swo, Herdeiro:2023lze}. In the massive theories, the breakdown occurs at a finite field amplitude set by the mass, which allows such an interpretation. In the massless theories, by contrast, even the small-amplitude limit is problematic, so these theories cannot serve as EFTs expanded around the trivial vacuum. Our results therefore indicate that the massless limit is not an exceptional case of loss of hyperbolicity, and suggest that a sensible EFT truncation of a fundamental vector field theory should include a nonzero mass term.

The paper is organized as follows. In Sec.~\ref{sec: massive loss of hypo review}, we briefly review the loss of hyperbolicity in the massive vector theories with a self interaction potential and with a cubic derivative self interaction. In Sec.~\ref{sec: massless self interaction potential}, we analyze the massless self interaction potential and identify its longitudinal sector. In Sec.~\ref{sec: massless cubic derivative self interaction}, we perform a similar analysis of the massless cubic derivative self interaction. We summarize our results and discuss their implications in Sec.~\ref{sec: conclusion}. Throughout, we work in flat Minkowski spacetime in Cartesian coordinates, with the mostly plus metric signature $(-,+,\dots,+)$, and set $c=1$.

\section{Loss of hyperbolicity in massive self-interacting vectors}
\label{sec: massive loss of hypo review}

In this section we review how hyperbolicity is lost in two massive self-interacting vector field theories: the Proca field with a self interaction potential~\cite{Coates:2022qia,Clough:2022ygm,Mou:2022hqb,Coates:2022nif,Coates:2023dmz}, and the Proca field with the simplest derivative self interaction allowed in generalized Proca theories~\cite{Unluturk:2023qgk}.

Both analyses follow the same route. The divergence of the field equations yields a generalized Lorenz condition, which is then used to bring the equations into a form with a nondegenerate principal part. Linearizing around an arbitrary background and freezing the coefficients, the dispersion relation obtained from the principal symbol is governed, besides $g_{\mu\nu}$, by an \emph{effective metric} $\bar g_{\mu\nu}$ that depends on the vector field and possibly its derivatives. Since the frozen-coefficient problem has to be well posed for the original nonlinear problem to be well posed~\cite{Sarbach:2012pr}, a $\bar g_{\mu\nu}$ that is not Lorentzian signals the loss of hyperbolicity.

\subsection{Self interaction potential}
\label{subsec: self interaction potential}

Consider the Lagrangian
\begin{equation}
\label{eq: self interaction potential lagrangian}
  \mathcal{L} = -\frac{1}{4}F_{\mu\nu}F^{\mu\nu} - \frac{1}{2}m^2X^2 - \frac{\lambda}{4}\left(X^2\right)^2 ,
\end{equation}
where $F_{\mu\nu}=\partial_\mu X_\nu-\partial_\nu X_\mu$, $X^2=X_\mu X^\mu$, and $\lambda$ is the self interaction coupling.\footnote{Our $\lambda$ corresponds to $\lambda m^2$ in Refs.~\cite{Coates:2022qia, Coates:2023dmz, Unluturk:2023qgk}.} The field equations read
\begin{equation}
\label{eq: potential field equations}
  \partial_\mu F^{\mu\nu} = z X^\nu, \qquad z \equiv m^2 + \lambda X^2 . 
\end{equation}
Taking the divergence of Eq.~\eqref{eq: potential field equations} and using the antisymmetry of $F^{\mu\nu}$ gives the generalized Lorenz condition
\begin{equation}
\label{eq: quartic potential Lorenz condition}
  \partial_\nu\left(zX^\nu\right) = 0 \quad\Longrightarrow\quad \rho = -X^\nu\partial_\nu \ln |z|,
\end{equation}
where $\rho\equiv\partial_\mu X^\mu$. We stress that this is a consequence of the field equations, not a gauge choice. Using $\partial_\mu F^{\mu\nu}=\Box X^\nu-\partial^\nu\rho$, with $\Box=\partial^\mu\partial_\mu$, and Eq.~\eqref{eq: quartic potential Lorenz condition}, the field equations become
\begin{equation}
  \Box X^\nu + \partial^\nu\!\left(X^\mu\partial_\mu\ln |z|\right) = zX^\nu , \label{eq: potential wavelike form}
\end{equation}
whose principal part, $\Box X^\nu + (2\lambda/z)X_\mu X_\alpha\,\partial^\nu\partial^\mu X^\alpha$, is nondegenerate.

To analyze the hyperbolicity of Eq.~\eqref{eq: potential wavelike form}, we perturb an arbitrary background solution as $X_\mu\to X_\mu+\delta X_\mu$ and keep terms linear in $\delta X_\mu$. On sufficiently small scales, the background can be treated as constant. The nonlinear problem can only be well posed if this linear, frozen-coefficient problem is~\cite{Sarbach:2012pr}. We then go to Fourier space, where $\chi_\mu$ denotes the Fourier transform of $\delta X_\mu$ and each derivative becomes $\partial_\mu\to ik_\mu$. In the high-$k$ limit, the terms with the highest number of derivatives dominate, and the linearized equation reduces to $-P(k)^\beta{}_\nu\chi_\beta=0$, which defines the principal symbol
\begin{equation}
  P(k)^\beta{}_\nu = k^2\delta^\beta{}_\nu + \frac{2\lambda}{z}X_\mu X^\beta k_\nu k^\mu ,
\end{equation}
where $k^2=k_\mu k^\mu$, and $X_\mu$ and $z$ now stand for their background values. Nontrivial solutions $\chi_\mu$ exist only if $\det P(k)=0$, which is the dispersion relation for high-frequency modes. The determinant factorizes as
\begin{equation}
\label{eq: det of principal_symbol quartic potential}
  \det P(k) = \left(k^2\right)^{D-1}\, \frac{\bar g_{\alpha\beta}k^\alpha k^\beta}{z} = 0,
\end{equation}
where $D$ is the number of spacetime dimensions and
\begin{equation}
\label{eq: effective metric for the self interaction potential}
    \bar g_{\alpha\beta} = z\,g_{\alpha\beta} + 2\lambda X_\alpha X_\beta.
\end{equation}
Hence, in addition to the standard modes with $g_{\alpha\beta}k^\alpha k^\beta=0$, there are modes that propagate on the effective metric $\bar g_{\alpha\beta}$. Its determinant follows from the matrix determinant lemma,
\begin{equation}
\label{eq: det of quartic potential effective metric}
  \bar g \equiv \det\bar g_{\alpha\beta} = - \left(m^2 + \lambda X^2\right)^{D-1} \left(m^2+3\lambda X^2\right).
\end{equation}
For small fields $\bar g_{\alpha\beta}\simeq m^2g_{\alpha\beta}$ is Lorentzian. As $\lambda X^2$ becomes more negative, however, $\bar g_{\alpha\beta}$ degenerates at $\lambda X^2=-m^2/3$, before $z$ vanishes, and its signature is no longer Lorentzian beyond this point. The direction along $X^\mu$ flips sign: for spacelike $X^\mu$ it becomes a second timelike direction, while for timelike $X^\mu$ the only timelike direction becomes spacelike and $\bar g_{\alpha\beta}$ turns euclidean.

In either case, the frequencies obtained from $\bar g_{\alpha\beta}k^\alpha k^\beta=0$ become complex for some wave vectors, and the corresponding modes grow as $e^{|\omega|t}$ with $|\omega|\propto|k|$. Arbitrarily high-frequency perturbations then grow arbitrarily fast, the equations are no longer wavelike, and the initial value problem ceases to be well posed~\cite{Sarbach:2012pr,Stewart:2002vd}. In $1+1$ dimensions this structure is especially transparent. The principal part can be written as $z^{-1}\bar g^{\alpha\beta}\partial_\alpha\partial_\beta X^\nu +(2\lambda/z)X_\alpha X_\beta\,\partial^\alpha F^{\nu\beta}$, with indices raised by $g^{\mu\nu}$. The second term vanishes in $1+1$ dimensions, so the principal part is exactly the wave operator of $\bar g_{\alpha\beta}$~\cite{Coates:2022qia}.

These considerations show that time evolution does not exist in some parts of the configuration space. More importantly, such configurations are reached dynamically. Initial data with a Lorentzian $\bar g_{\alpha\beta}$ can evolve, in finite time and without any external driving or spacetime curvature, into configurations where $\bar g_{\alpha\beta}$ is singular~\cite{Coates:2022qia,Clough:2022ygm,Mou:2022hqb}. This can happen even for arbitrarily small initial amplitudes~\cite{Coates:2023dmz}. This physical breakdown should be distinguished from the coordinate singularity $\bar g_{tt}=0$, which also halts numerical evolution in a given foliation but can be removed by a different choice of time coordinate~\cite{Coates:2022nif}.

\subsection{Cubic derivative self interaction}
\label{subsec: cubic derivative self interaction}

The simplest generalized Proca theory~\cite{Tasinato:2014eka,Heisenberg:2014rta} with a derivative self interaction is
\begin{equation}
  \mathcal{L} = -\frac{1}{4}F_{\mu\nu}F^{\mu\nu} - \frac{1}{2}m^2X^2 - \frac{1}{2}\lambda X^2\,\partial_\mu X^\mu ,
\end{equation}
which corresponds to the cubic term $f_3(X^2)\,\partial_\mu X^\mu$ with $f_3\propto X^2$; a constant $f_3$ would only contribute a total derivative. The field equations are
\begin{equation}
  \partial_\mu F^{\mu\nu} + \lambda\left(X_\mu\partial^\nu X^\mu - X^\nu\rho\right) = m^2X^\nu , \label{eq: derivative field equations}
\end{equation}
and their divergence gives the generalized Lorenz condition
\begin{equation}
  X_\mu\Box X^\mu - X^\mu\partial_\mu\rho = \rho^2 + \frac{m^2}{\lambda}\rho - \partial_\mu X_\nu\,\partial^\mu X^\nu . \label{eq: derivative Lorenz condition}
\end{equation}
Unlike Eq.~\eqref{eq: quartic potential Lorenz condition}, this cannot be solved algebraically for $\rho$. Instead, contracting Eq.~\eqref{eq: derivative field equations} with $X_\nu$ and eliminating $X^\mu\partial_\mu\rho$ with Eq.~\eqref{eq: derivative Lorenz condition}, one obtains a quadratic equation for $\rho$,
\begin{equation}
  \rho^2 + a\rho + b = 0, \label{eq: quadratic equation for rho}
\end{equation}
with
\begin{subequations}
\begin{align}
  a &= \frac{m^2}{\lambda} - \lambda X^2 , \\
  b &= \lambda X^\mu X^\nu\partial_\mu X_\nu - \partial_\mu X_\nu\,\partial^\mu X^\nu - m^2X^2 .
\end{align}
\end{subequations}
Differentiating Eq.~\eqref{eq: quadratic equation for rho} gives $\partial_\nu\rho=-(\rho\,\partial_\nu a+\partial_\nu b)/(2\rho+a)$. Inserting this into Eq.~\eqref{eq: derivative field equations} yields
\begin{equation}
  \Box X^\nu + \frac{\rho\,\partial^\nu a+\partial^\nu b}{2\rho+a} + \lambda\left(X_\mu\partial^\nu X^\mu - X^\nu\rho\right) = m^2X^\nu ,
\end{equation}
which, together with Eq.~\eqref{eq: quadratic equation for rho}, is equivalent to Eq.~\eqref{eq: derivative field equations}. The principal part,
\begin{equation}
  \Box X^\nu + \frac{\lambda X^\alpha X^\beta - 2\partial^\alpha X^\beta}{2\rho+a}\, \partial^\nu\partial_\alpha X_\beta ,
\end{equation}
is now nondegenerate, in that it includes the second time derivative of each component of $X_\mu$.

Proceeding exactly as in Sec.~\ref{subsec: self interaction potential}, the dispersion relation becomes $\det P(k)=(k^2)^{D-1}\,\bar g_{\alpha\beta}k^\alpha k^\beta/(2\rho+a)=0$, now with the effective metric
\begin{equation}
  \bar g_{\alpha\beta} = (2\rho+a)\,g_{\alpha\beta} + \lambda X_\alpha X_\beta - 2\partial_{(\alpha}X_{\beta)} .
\end{equation}
The essential new feature is that $\bar g_{\alpha\beta}$ depends on the derivatives of the field as well as its values. Consequently, configurations with arbitrarily small amplitude can be non-hyperbolic from the outset if they contain sufficiently high-$k$ Fourier modes. As before, in $1+1$ dimensions the principal part (multiplied by $2\rho+a$) is exactly $\bar g^{\alpha\beta}\partial_\alpha\partial_\beta X^\nu$, because the remaining term, $(\lambda X_\alpha X_\beta-2\partial_\alpha X_\beta)\,\partial^\alpha F^{\nu\beta}$, can be reduced to lower order using Eq.~\eqref{eq: derivative field equations}. We also note that Eq.~\eqref{eq: derivative field equations} is invariant under $\lambda\to-\lambda$, $X_\mu\to-X_\mu$, under which $\bar g_{\alpha\beta}\to-\bar g_{\alpha\beta}$. The occurrence of loss of hyperbolicity is therefore independent of the sign of $\lambda$.

To see the breakdown explicitly, consider $1+1$ dimensions with coordinates $(t,x)$. Let $(X^t, X^x) = (\phi,A)$ and $E\equiv-\dot A-\partial_x\phi$, where an overdot denotes $\partial_t$. Eq.~\eqref{eq: derivative field equations} and the quadratic Eq.~\eqref{eq: quadratic equation for rho} can then be written as the first-order system
\begin{subequations}
\label{eq: 1+1 equations all}
\begin{align}
  \dot A &= -E - \partial_x\phi , \\
  \bar g_{tt}\,\dot\phi &= -\left(\phi\,\partial_xE + m^2A^2 + \lambda A\phi\,\partial_x\phi\right) \nonumber\\
  &\quad + \frac{m^2}{\lambda}\partial_xA + \dot A^2 + (\partial_x\phi)^2 , \label{eq: 1+1 phi evolution}\\
  \dot E &= m^2A + \lambda\left(\phi\,\partial_x\phi + A\dot\phi\right), \label{eq: 1+1 E evolution}
\end{align}
\end{subequations}
subject to the constraint
\begin{equation}
  \mathcal{C} \equiv \partial_xE - \lambda A\left(E+\partial_x\phi\right) + \lambda\phi\,\partial_xA + m^2\phi = 0 , \label{eq: 1+1 constraint}
\end{equation}
where
\begin{equation}
  \bar g_{tt} = \lambda A^2 - 2\partial_xA - \frac{m^2}{\lambda} .
\end{equation}
Here Eqs.~\eqref{eq: 1+1 E evolution} and \eqref{eq: 1+1 constraint} are the $x$ and $t$ components of Eq.~\eqref{eq: derivative field equations}, and Eq.~\eqref{eq: 1+1 phi evolution} follows from Eq.~\eqref{eq: quadratic equation for rho} after using the constraint. The field carries a single propagating degree of freedom in $1+1$ dimensions, so two of $\{\phi,A,E\}$ can be specified freely on the initial slice and the third is fixed by Eq.~\eqref{eq: 1+1 constraint}. Using Eq.~\eqref{eq: 1+1 equations all} to eliminate $\dot\phi$ and $\dot{A}$, the determinant of the effective metric becomes, on the constraint surface $\mathcal{C} = 0$,
\begin{equation}
  \bar g = E^2 + m^2\left(\phi^2 - A^2\right) - \left(\frac{m^2}{\lambda}\right)^2. \label{eq: 1+1 determinant}
\end{equation}

Equation~\eqref{eq: 1+1 determinant} makes the role of the field derivatives manifest. At a point where $\phi=A=0$, we have $\bar g=E^2-(m^2/\lambda)^2$, which is positive for large enough $|E|=|\dot A+\partial_x\phi|$, however small the field values are. The dynamical version of this breakdown was demonstrated numerically in Ref.~\cite{Unluturk:2023qgk} for initial data of the form $A=0$, $E=\alpha(1+\beta x)e^{-x^2/2\sigma^2}$, with $\phi=-\partial_xE/m^2$ from the constraint. Starting from $\bar g<0$ everywhere, the evolution reaches $\bar g=0$ in finite time without encountering the coordinate singularity $\bar g_{tt}=0$. Beyond this point, the convergence of the numerical solutions with resolution is reversed, as expected from the unbounded growth of high-frequency modes. This establishes that dynamical loss of hyperbolicity is not specific to self interaction potentials; it also occurs for derivative self couplings.

\section{Massless self-interacting vector theory}
\label{sec: massless self interaction potential}

Let us now investigate the self-interacting vector field with no intrinsic mass, i.e., Lagrangian \eqref{eq: self interaction potential lagrangian} with $m = 0$:
\begin{equation}
\label{eq: lagrangian of massless quartic self interaction}
    \mathcal{L} = -\frac{1}{4}F_{\mu\nu}F^{\mu\nu} - \frac{\lambda}{4} \left(X^2\right)^2.
\end{equation}
Although there is no mass in this theory, there is again no gauge symmetry due to the self interaction. Hence, in four dimensions, this is again a vector field that carries three degrees of freedom.

Recently, it was proposed \cite{BanerjeeSingh2025} that this theory might be free of the hyperbolicity problems that the massive theory in Eq.~\eqref{eq: self interaction potential lagrangian} suffers from. However, this has been disputed \cite{Ramazanoglu:2026zmc} as it looks like there may still be hyperbolicity problems. We shall now look at what actually happens in the problematic points identified in \cite{Ramazanoglu:2026zmc}, and whether those problems can be remedied in some way. For this, we turn to the effective metric in Eq.~\eqref{eq: effective metric for the self interaction potential}, which becomes, for $m = 0$,
\begin{equation}
\label{eq: massless quartic potential effective metric}
    \bar g_{\alpha\beta} = \lambda X^2 g_{\alpha\beta} + 2\lambda X_\alpha X_\beta.
\end{equation}
The determinant of this is
\begin{equation}
\label{eq: determinant massless quartic potential}
    \bar{g} = - 3 \left(\lambda X^2\right)^D,
\end{equation}
which is simply the $m \to 0$ limit of Eq.~\eqref{eq: det of quartic potential effective metric}.

Another way of looking at this issue is by scaling the effective metric \eqref{eq: massless quartic potential effective metric} by $z = \lambda X^2$ to get
\begin{equation}
\label{eq: effective metric scaled by z}
    \bar{\bar{g}}_{\alpha\beta} = g_{\alpha\beta} + \frac{2\lambda}{z} X_\alpha X_\beta.
\end{equation}
The effective metrics \eqref{eq: massless quartic potential effective metric} and \eqref{eq: effective metric scaled by z} are equivalent as long as $z \neq 0$. Taking the determinant of \eqref{eq: effective metric scaled by z}, we get
\begin{equation}
    \bar{\bar{g}} = -3.
\end{equation}
Using this, it has been argued in \textcite{BanerjeeSingh2025} that since the determinant has a constant negative signature, the field equations are always hyperbolic in this theory, thus, the massless limit of the self-interacting vector field is free of loss of hyperbolicity problems. However, the metric \eqref{eq: effective metric scaled by z} is ill-defined in the limit $z \to 0$, and the determinant of the equivalent effective metric, Eq.~\eqref{eq: determinant massless quartic potential}, although never positive (in an even number of dimensions), hits zero when $z = \lambda X^2$ becomes zero. It has therefore been argued in \textcite{Ramazanoglu:2026zmc} that the massless self-interacting vector still suffers from loss of hyperbolicity.

The issue is not easily settled, however, because the derivation of the effective metric itself assumes $z \neq 0$ in Eq.~\eqref{eq: quartic potential Lorenz condition}, hence the conclusions about the $z=0$ case require care. Note that, the principal part of any equation can be made singular by multiplying the whole equation by a quantity that becomes zero during the evolution. Conversely, if the effective metric $\bar{g}_{\alpha\beta}$ momentarily becomes singular before becoming Lorentzian again, one might hope to evolve the system past the point $\bar{g} = 0$. Also note that the original equations of motion, Eq.~\eqref{eq: potential field equations}, do not contain a diverging $z^{-1}$ term, and naively, they yield Maxwell's equations in the limit $z \to 0$, which are hyperbolic. Of course, due to the gauge invariance being broken, the field carries a longitudinal mode in addition to the Maxwell modes, whose evolution is left undetermined by Maxwell's equations. One therefore cannot come to a conclusion about the hyperbolicity of the entire system in the $z \to 0$ limit just by looking at Maxwell's equations; one also needs to know how the longitudinal mode evolves, and in the following we want to determine this evolution without assuming $z \neq 0$.

The limit $z \to 0$ of the massless theory is formally the vanishing self interaction limit $\lambda \to 0$, which is analogous to the massless limit $m \to 0$ of the free Proca theory. It is therefore possible to gain an understanding of the longitudinal sector of the theory in a process similar to the St\"uckelberg trick \cite{Stueckelberg:1938hvi, Stueckelberg:1938b, Ruegg:2003ps}. Namely, we restore the gauge symmetry in the Lagrangian \eqref{eq: lagrangian of massless quartic self interaction} by introducing an extra scalar field $\pi$ through $X_\mu \to X_\mu + \partial_\mu \pi$, which does not change $F_{\mu\nu}$, so that the Lagrangian becomes
\begin{equation}
\label{eq: quartic potential stuckelberg lagrangian}
    \mathcal{L}_\text{S} = - \frac{1}{4}F_{\mu\nu}F^{\mu\nu} - \frac{\lambda}{4} \left[\left(X_\mu + \partial_\mu \pi\right) \left(X^\mu + \partial^\mu \pi \right) \right]^2.
\end{equation}
This theory is now invariant under the combined gauge transformation $X_\mu \to X_\mu + \partial_\mu\eta$ and $\pi \to \pi - \eta$, and it is equivalent to the original Lagrangian \eqref{eq: lagrangian of massless quartic self interaction} as can be seen by fixing the gauge to $\pi = 0$. Thus, any configuration $X_\mu$ in the original theory is gauge equivalent to many configurations in the new theory. In particular, one can impose the Lorenz condition $\partial_\mu X^\mu = 0$ (which is now a gauge choice) so that $X_\mu$ is purely transverse and the longitudinal degree of freedom is carried entirely by $\pi$.

Letting $V_\mu = X_\mu + \partial_\mu\pi$, the equations of motion that follow from Eq.~\eqref{eq: quartic potential stuckelberg lagrangian} are
\begin{subequations}
\label{eq: stuckelberg eom}
\begin{align}
    \square X^\nu &= \lambda V^2 V^\nu,\\
    \left(\lambda V^2 g_{\mu\nu} + 2\lambda V_\mu V_\nu \right) \partial^\mu \partial^\nu \pi &= -2 \lambda V^\mu V^\nu \partial_\mu X_\nu.
\end{align}
\end{subequations}
Thus, the principal part of the full $(X_\mu, \pi)$ system is block diagonal and that of $\pi$ is determined by the effective metric~\eqref{eq: massless quartic potential effective metric} (with $X_\mu \to V_\mu)$. We therefore arrive at the same effective metric without assuming $z \neq 0$.

Concentrating on the purely longitudinal ($X_\mu = 0$) part of Eq.~\eqref{eq: quartic potential stuckelberg lagrangian}, we get the Lagrangian
\begin{equation}
\label{eq: longitudinal sector k-essence lagrangian}
    \mathcal{L}_\text{long.} = - \frac{\lambda}{4} \left(\partial_\mu \pi \, \partial^\mu \pi \right)^2.
\end{equation}
Thus, the longitudinal part behaves as a scalar with a non-standard kinetic Lagrangian. The Lagrangian \eqref{eq: longitudinal sector k-essence lagrangian} belongs to the class of k-\emph{essence} theories used in cosmology, whose hyperbolicity character is well-known \cite{Rendall:2005fv, Babichev:2007dw, Papallo:2017qvl, Bernard:2019fjb, Bezares:2020wkn, Lara:2021piy}. Setting $Y = -(1/2) \partial_\mu \pi \, \partial^\mu \pi$, the Lagrangian is simply $\mathcal{L}_\text{long.} = f(Y) = - \lambda Y^2$. It can be easily seen that the principal part of the equation of motion that follows from such a Lagrangian is given by $\tilde{g}_{\mu\nu} \partial^\mu \partial^\nu \pi$, where the effective metric is
\begin{equation}
    \tilde{g}_{\mu\nu} = f_{,Y} \, g_{\mu\nu} - f_{,YY} \partial_\mu \pi \, \partial_\nu \pi,
\end{equation}
where $(\dots)_{,Y}$ denotes derivative with respect to $Y$. In our case, this naturally gives Eq.~\eqref{eq: massless quartic potential effective metric}.

It is known that for the equation of motion described by the \textit{k}-essence Lagrangian $f(Y)$ to be hyperbolic, a necessary condition is
\begin{equation}
\label{eq: k-essence hyperbolicity inequality}
    1 + 2Y \frac{f_{,YY}}{f_{,Y}} > 0,
\end{equation}
which is required for the determinant of the effective metric to be negative. This is not sufficient, however; one also needs $f_{,Y}$ to be nowhere vanishing or infinite, since such points correspond to true singularities of the effective metric \cite{Babichev:2007dw}. Thus, in our case, $f_{,Y} \sim Y$ must be nonzero for the equations to be well-posed. Note that, if the mass were nonzero, i.e., if we had applied the same procedure to the Lagrangian \eqref{eq: self interaction potential lagrangian} with $m \neq 0$, we would have got $f(Y) = m^2 Y - \lambda Y^2$. Therefore, the mass term provides the St\"uckelberg field with the standard kinetic term $Y$, and the self interaction potential behaves as a higher-order correction. The mass term thus guarantees that the small amplitude limit $Y \to 0$ is well-behaved in that both Eq.~\eqref{eq: k-essence hyperbolicity inequality} and the condition $f_{,Y} \neq 0$ are satisfied. The question is then whether the field can grow to values that cause loss of hyperbolicity.

In the absence of the mass term, the small amplitude limit itself becomes problematic, as well as any null configuration with $Y \sim X^2 = 0$ that may not be ``small'' in the euclidean sense. This is especially important when such a vector theory is viewed as an \emph{effective field theory} (EFT). A theory in which hyperbolicity can be dynamically lost cannot be physical when viewed as a fundamental theory, since time evolution becomes ill-posed. However, the theory can be an approximate, or effective, description of a fundamental theory which is free of hyperbolicity problems \cite{Aoki:2022woy, Coates:2023swo, Herdeiro:2023lze}. Then, loss of hyperbolicity in the effective theory does not signal a breakdown of physics, but merely a breakdown of the approximation scheme. For this to be the case, however, loss of hyperbolicity must occur at scales larger than the scale of the EFT. When even the zero amplitude limit of the theory suffers from hyperbolicity problems, this means that the theory cannot even be useful as an EFT expanded around the trivial vacuum. Our results therefore suggest that a sensible EFT truncation of a fundamental vector field theory should include a nonzero mass term.

From Eq.~\eqref{eq: stuckelberg eom} we see that the presence of a longitudinal mode is necessary here for loss of hyperbolicity to appear; the transverse part simply follows a wave equation. Therefore, the question of hyperbolicity boils down to how the longitudinal part evolves. We shall see in the next section that this is not the case for derivative self couplings, though, since such couplings introduce additional derivative terms in the field equations, which mix the principal parts of the transverse and longitudinal sectors.

For completeness, we now show that even if the field is not small in the euclidean sense, passage from a timelike configuration to a spacelike one or vice versa (where the field becomes null and thus the effective metric becomes singular for a moment) still comes with ill-posedness. As we have noted above, it is in principle possible that when the vector field becomes null for a moment and then goes back to being non-null, the effective metric can go back to being Lorentzian after momentarily becoming singular. We remark that the question of the effective metric becoming singular before being Lorentzian again has also been encountered in the context of $2$-forms \cite{Unluturk:2024ltf}. There it has been seen that time evolution of the equations becomes ill-posed once $\bar{g}$ hits zero, in that the temporal direction changes in comparison with the spacetime metric. Here we carry the same analysis and calculate the eigenvalues of Eq.~\eqref{eq: massless quartic potential effective metric}. In a given reference frame in 1+3 dimensions, with $(X_\mu) = (X_0, \mathbf{X})$, they read as
\begin{equation}
    \lambda X^2, \quad \lambda X^2, \quad
    \lambda X_\text{E}^2 \pm \lambda \sqrt{\left(X_\text{E}^2\right)^2 + 3 \left(X^2\right)^2},
\end{equation}
where $X_\text{E}^2 = (X_0)^2 + \mathbf{X}^2$ is the euclidean squared norm. It can be seen that, of these four eigenvalues, three of them have the same sign as $\lambda X^2$ and one of them the opposite sign. Thus, if $\lambda X^2$ changes sign, the number of negative eigenvalues changes, or, if we reabsorb a minus sign into the definition of the effective metric, the temporal direction changes. Therefore, just as with $2$-forms, time evolution becomes ill-posed.

\section{Massless cubic derivative self interaction}
\label{sec: massless cubic derivative self interaction}

We now consider the derivative coupling from Sec.~\ref{subsec: cubic derivative self interaction} with $m=0$:
\begin{equation}
  \mathcal{L} = -\frac{1}{4}F_{\mu\nu}F^{\mu\nu} - \frac{1}{2}\lambda X^2\,\partial_\mu X^\mu.
\end{equation}
The field equations become
\begin{equation}
  \partial_\mu F^{\mu\nu} + \lambda\left(X_\mu\partial^\nu X^\mu - X^\nu\rho\right) = 0. \label{eq: massless field equations}
\end{equation}
Again, there is no gauge symmetry, hence, the divergence of Eq.~\eqref{eq: massless field equations},
\begin{equation}
  X_\mu\Box X^\mu - X^\mu\partial_\mu\rho = \rho^2 - \partial_\mu X_\nu\,\partial^\mu X^\nu ,
\end{equation}
is still a condition imposed by the field equations rather than a gauge choice. The derivation of Sec.~\ref{subsec: cubic derivative self interaction} carries over unchanged. The divergence $\rho$ satisfies the quadratic equation~\eqref{eq: quadratic equation for rho}, now with
\begin{subequations}
\begin{align}
  a &= -\lambda X^2 , \\
  b &= \lambda X^\mu X^\nu\partial_\mu X_\nu - \partial_\mu X_\nu\,\partial^\mu X^\nu ,
\end{align}
\end{subequations}
and the dynamics is governed by the effective metric
\begin{equation}
  \bar g_{\alpha\beta} = \left(2\rho - \lambda X^2\right) g_{\alpha\beta} + \lambda X_\alpha X_\beta - 2\partial_{(\alpha}X_{\beta)} . \label{eq: massless derivative effective metric}
\end{equation}

In 1+1 dimensions, setting $m=0$ in Eq.~\eqref{eq: 1+1 determinant}, the determinant of the effective metric reduces to
\begin{equation}
  \bar g = E^2 \geq 0 . \label{eq: massless 1+1 determinant on constraint surface}
\end{equation}
In two dimensions, a metric is Lorentzian if and only if its determinant is negative. Therefore, $\bar g_{\alpha\beta}$ is never Lorentzian: it is degenerate wherever $E=0$, and euclidean everywhere else. In the massive theory, the term $-(m^2/\lambda)^2$ in Eq.~\eqref{eq: 1+1 determinant} ensures that $\bar g<0$ for sufficiently small fields. Without it, there is no initial data at all for which the field equations are hyperbolic. In contrast to the massive case, hyperbolicity is not lost during the evolution; it is absent from the outset. Note that this is different from the massless self interaction potential: The determinant~\eqref{eq: determinant massless quartic potential} is never positive in 1+1 dimensions.

We emphasize that in $1+1$ dimensions this conclusion concerns the entire principal part of the field equations, not only a subset of the modes. As discussed in Sec.~\ref{subsec: cubic derivative self interaction}, the principal part in $1+1$ dimensions, multiplied by $2\rho+a$, is exactly $\bar g^{\alpha\beta} \partial_\alpha \partial_\beta X^\nu$. The field equations are thus wave equations whenever $\bar g_{\alpha\beta}$ is Lorentzian, but since $\bar g_{\alpha\beta}$ is euclidean as long as $E \neq 0$, the massless field equations are of the Laplace type and elliptic.

The situation is, however, different in $1+3$ dimensions. Writing similarly $(X^\mu) = (\phi,\mathbf{A})$ and $\mathbf{E}\equiv-\dot{\mathbf{A}}-\nabla\phi$, the $t$ component of Eq.~\eqref{eq: massless field equations} gives the constraint
\begin{equation}
  \nabla\cdot\mathbf{E} - \lambda\,\mathbf{A}\cdot\left(\mathbf{E}+\nabla\phi\right) + \lambda\phi\,\nabla\cdot\mathbf{A} = 0 , \label{eq: 3+1 constraint}
\end{equation}
which, in $1+1$ dimensions reduces to Eq.~\eqref{eq: 1+1 constraint} with $m=0$. Consider now the initial configuration
\begin{equation}
  \mathbf{E}=0, \qquad \phi = 0, \qquad \mathbf{A} = (-sy, sx, A_0),
\end{equation}
where $s, A_0 \neq 0$ are constants. Note that this configuration satisfies the constraint~\eqref{eq: 3+1 constraint}. For this configuration one has $\dot{\mathbf{A}} = 0$ and $\nabla \cdot \mathbf{A} = 0$, hence $\rho=\dot\phi$. From Eq.~\eqref{eq: quadratic equation for rho} we then get
\begin{equation}
\label{eq: phidot for specific configuration}
  \dot\phi = - \frac{2s^2}{\lambda \mathbf{A}^2}.
\end{equation}

With these, the determinant of the effective metric~\eqref{eq: massless derivative effective metric} becomes
\begin{equation}
  \bar g = - \frac{4s^2 \left[\left(\lambda \mathbf{A}^2\right)^2 + 4s^2\right]^2}{\left(\lambda \mathbf{A}^2\right)^2}. \label{eq: 3+1 determinant}
\end{equation}
Thus, in contrast to the $1+1$ dimensional case, the massless theory in $1+3$ dimensions admits configurations that satisfy the constraint and have $\bar g<0$. Note that this example also shows why things change in 1+3 dimensions: This $\mathbf{A}$ configuration has a nonzero curl\footnote{We do not call this the ``magnetic field" since $\mathbf{A}$ is not a gauge field here; it is the physical field itself.} $\mathbf{B} = \nabla \times \mathbf{A} = 2s \hat{\mathbf{z}}$, which does not exist in 1+1 dimensions and which contributes negatively to the determinant.

Note, however, that $\mathbf{A}$ does not decay at spatial infinity in this example. In fact, as in the case of the self interaction potential discussed in Sec.~\ref{sec: massless self interaction potential}, there is no small-amplitude regime in which the dynamics reduces to that of the Proca theory, and the effective metric of any decaying configuration degenerates at infinity. There is, however, an important difference between the two theories. For the self interaction potential, the massless effective metric $\bar{g}_{\alpha\beta} = \lambda X^2g_{\alpha\beta} + 2\lambda X_\alpha X_\beta$ is determined by the field values alone. Here, in contrast, if the field and its derivatives are small, the leading part of the effective metric is
\begin{equation}
\label{eq: cubic derivative eff metric linearized}
  \bar g_{\alpha\beta} \simeq 2\left(\rho\,g_{\alpha\beta} - \partial_{(\alpha}X_{\beta)}\right),
\end{equation}
which depends on the derivatives of the field alone. This does not mean, however, that every configuration with small initial data falls into this regime. Since the field equations are nonlinear, scaling down a solution does not yield another solution. Only the initial data can be scaled freely, whereas $\dot\phi$ is determined by Eq.~\eqref{eq: quadratic equation for rho}, and it does not have a well-defined limit as $X_\mu\to0$: depending on how the limit is taken, it may vanish, remain finite, or diverge. For instance, Eq.~\eqref{eq: phidot for specific configuration} is unchanged when $s$ and $A_0$ are scaled down by the same factor, so that initial data of arbitrarily small amplitude lead to time derivatives of order unity. Whenever the field and its derivatives are small, though, whether the configuration is healthy depends on the derivatives of the field, not on its values.

The issue with the small amplitude limit can again be made explicit with a St\"uckelberg decomposition $X_\mu \to X_\mu+\partial_\mu\pi$, where the scalar $\pi$ carries the longitudinal mode. The mass term contributes $-m^2 (\partial\pi)^2 / 2$, i.e., the kinetic term of $\pi$, whereas the derivative self interaction contributes $-\lambda (\partial\pi)^2 \square\pi / 2$, the cubic Galileon term, together with terms that couple $\pi$ to $X_\mu$. At $m=0$, $\pi$ therefore has no standard quadratic kinetic term. For a pure gradient, $X_\mu = \partial_\mu\pi$,\footnote{This is only for simplicity. The analysis can be carried out with a nonzero transverse part as in Sec.~\ref{sec: massless self interaction potential}.} the leading-order equation for $\pi$ becomes the Galileon equation
\begin{equation}
\label{eq: galileon eom}
  \left(\Box\pi\right)^2 - \partial_\mu\partial_\nu\pi\,\partial^\mu\partial^\nu\pi = 0 ,
\end{equation}
whose linearization around a background $\pi$ has the operator $2(\Box\pi\,g^{\mu\nu}-\partial^\mu\partial^\nu\pi)\,\partial_\mu\partial_\nu$, which corresponds to Eq.~\eqref{eq: cubic derivative eff metric linearized}. Whether this operator is hyperbolic depends on the background, at any amplitude. In $1+1$ dimensions, the Galileon equation is proportional to $\partial_t^2\pi\,\partial_x^2\pi-(\partial_t\partial_x\pi)^2=0$, the degenerate Monge--Amp\`ere equation \cite{Gutierrez:2016}. This is consistent with Eq.~\eqref{eq: massless 1+1 determinant on constraint surface}, since $E=0$ for a pure gradient, and hence $\bar g=0$. In any dimension, though, this operator degenerates on the trivial background $\pi = 0$.

We remark that, had we included the mass, we would have got the effective metric $\bar{g}_{\alpha\beta} = (2\square\pi + m^2/\lambda)g_{\alpha\beta} - 2\partial_\alpha\partial_\beta\pi$, which, in 1+1 dimensions has the constant determinant $\bar{g} = - m^4 / \lambda^2$. This shows that, while a hyperbolicity problem in the Galileon theory that corresponds to a generalized Proca theory implies a problem in the generalized Proca theory as well, the converse is not true. The Galileon theory that underlies the longitudinal mode can be healthy, while the full vector theory is not. In the full vector theory, a purely longitudinal configuration can still be perturbed with a transverse component. And the subleading terms which are not present in the linear expansion of the effective metric and which come from the terms that couple $\pi$ to $X_\mu$ can then cause a longitudinal configuration to lose hyperbolicity.

We lastly note that it was again possible to identify the ill-posedness of the equations by looking at the longitudinal sector. However, as mentioned, for this derivative coupling it is not necessary that the longitudinal sector is excited for loss of hyperbolicity to be observed. Due to the term proportional to the derivative of $X_\mu$ in Eq.~\eqref{eq: massless derivative effective metric}, the $k$ modes that are orthogonal to $X_\mu$ also see the effective metric, hence, may lose hyperbolicity.

\section{Conclusion}
\label{sec: conclusion}

The generalization of the Proca theory, which allows self interactions such that the equations of motion remain second order, does not have an Ostrogradsky ghost and propagates three degrees of freedom~\cite{Tasinato:2014eka, Heisenberg:2014rta, Allys:2015sht, BeltranJimenez:2016rff}. Nevertheless, already its simplest member suffers from loss of hyperbolicity~\cite{Unluturk:2023qgk}, as do massive vector fields with self interaction potentials~\cite{Clough:2022ygm, Mou:2022hqb, Coates:2022qia, Coates:2023dmz}. It has been suggested that removing the mass term may cure this problem, at least for the self interaction potential~\cite{BanerjeeSingh2025}, whereas \textcite{Ramazanoglu:2026zmc} argued that the problem is only moved elsewhere. 

We examined the hyperbolicity of massless self-interacting vector fields for the two simplest self interactions, a quartic potential and a cubic derivative self interaction, both of which belong to the generalized Proca framework. We examined how the hyperbolicity of the vector theory relates to the dynamics of its longitudinal sector, which is described by a \textit{k}-essence theory for the quartic interaction and by the cubic Galileon for the cubic derivative interaction.

For the quartic potential, the massless effective metric $\lambda X^2g_{\alpha\beta} + 2\lambda X_\alpha X_\beta$ degenerates at $X^2=0$. Rescaling it to a metric with a field-independent determinant~\cite{BanerjeeSingh2025} only moves this singularity into the field equations, since the rescaling breaks down at $z=\lambda X^2=0$, where the Lorenz-type constraint becomes singular. To settle whether this singularity is genuine, we used a St\"uckelberg decomposition, which shows that the longitudinal sector is a \textit{k}-essence theory~\cite{Babichev:2007dw} with the same effective metric as the vector theory, derived without the assumption $z \neq 0$. The problematic set $X^2=0$ corresponds to $f_{,Y}=0$ in this sector, where the effective metric of \textit{k}-essence has a true singularity that cannot be removed by a change of coordinates~\cite{Babichev:2007dw}. Since modes orthogonal to $X_\mu$ propagate on the spacetime metric, the pathology is a feature of the longitudinal sector alone. Moreover, whenever $\lambda X^2$ changes sign, the timelike direction of the effective metric changes, and time evolution becomes ill-posed, very similarly to the case of 2-forms~\cite{Unluturk:2024ltf}. The massless self interaction potential is therefore not free of loss of hyperbolicity.

Proca theory with the cubic derivative self interaction also exhibits a loss of hyperbolicity~\cite{Unluturk:2023qgk}. We have shown that, in the massless limit in $1+1$ dimensions, the determinant of the effective metric is non-negative on the constraint surface, so that the equations are elliptic wherever the electric field $E$ is nonzero and degenerate wherever it vanishes. Hence, there is no initial data for which they are hyperbolic. The longitudinal sector of the massless theory is a purely cubic Galileon interaction without a standard kinetic term, and its equation of motion is degenerate on the trivial background in any dimension. In $1+1$ dimensions, it is the degenerate Monge--Amp\`ere equation~\cite{Gutierrez:2016}, i.e., it is parabolic. Unlike in the case of the self interaction potential, the longitudinal sector need not even be excited for hyperbolicity to be lost, since the effective metric also acts on modes orthogonal to $X_\mu$ through its dependence on the derivatives of the field.

Even in the presence of derivative self interactions, the transversality condition $\partial_\mu X^\mu = 0$ ensures that the principal part of the transverse sector is the d'Alembert operator associated with the spacetime metric. Nevertheless, the hyperbolicity of the full theory need not coincide with this, since derivative self interactions affect the hyperbolicity of the full theory through coupling between the longitudinal and transverse sectors. For example, the massive vector theory with a cubic derivative self interaction can lose hyperbolicity even in $1+1$ dimensions. But the effective metric of the purely longitudinal sector, described by the cubic Galileon, does not show this.

The results from 1+1 dimensions cannot be extended directly to 1+3 dimensions. From explicit configurations that satisfy the constraint equation, we have shown that the determinant of the effective metric can be negative on the entire initial slice, so the theory is not ill-posed everywhere, unlike the 1+1 dimensional case. These configurations, however, do not decay at spatial infinity. More generally, the effective metric of any decaying configuration degenerates at infinity, and for small fields its signature is set by the derivatives of the field rather than by its values. Small initial data need not even remain small, since the time derivatives they determine through the constraint can be of order unity. These analyses show that the behavior of the derivative self-interacting theory also depends on the number of spacetime dimensions.

The two theories share a common feature that underlies these results. In the massive theories, the effective metric contains a field-independent part proportional to $m^2$, which ensures that sufficiently small fields propagate as in the Proca theory. This part is absent at $m=0$, so there is no small-amplitude regime in which the dynamics becomes linear. In terms of the longitudinal mode, the reason is simple: breaking the gauge symmetry of the Maxwell term makes this mode physical, but only the mass term provides it with an ordinary kinetic term. As discussed in Sec.~\ref{sec: massless self interaction potential}, this has a direct consequence for the interpretation of these theories as EFTs. Loss of hyperbolicity is acceptable in an EFT as long as it occurs outside the regime of validity of the effective description, which is possible in the massive theories~\cite{Aoki:2022woy, Coates:2023swo, Herdeiro:2023lze}. In the massless theories, even the zero-amplitude limit is problematic, so they cannot serve as EFTs expanded around the trivial vacuum. We therefore conclude that the massless limit is not an exception to the loss of hyperbolicity of self-interacting vector fields, and expect that a sensible EFT truncation of a fundamental vector field theory around small field amplitudes should include a nonzero mass term.


\acknowledgments
K.\.I.\"U is supported by the Scientific and Technological Research Council of Turkey (T\"UB\.ITAK) Grant Number 126F034. The authors used Claude and Gemini to assist with writing and symbolic computation. All AI-assisted outputs have been independently verified by the authors. Part of the symbolic computations was performed using Mathematica.


\begin{thebibliography}{46}%
\makeatletter
\providecommand \@ifxundefined [1]{%
 \@ifx{#1\undefined}
}%
\providecommand \@ifnum [1]{%
 \ifnum #1\expandafter \@firstoftwo
 \else \expandafter \@secondoftwo
 \fi
}%
\providecommand \@ifx [1]{%
 \ifx #1\expandafter \@firstoftwo
 \else \expandafter \@secondoftwo
 \fi
}%
\providecommand \natexlab [1]{#1}%
\providecommand \enquote  [1]{``#1''}%
\providecommand \bibnamefont  [1]{#1}%
\providecommand \bibfnamefont [1]{#1}%
\providecommand \citenamefont [1]{#1}%
\providecommand \href@noop [0]{\@secondoftwo}%
\providecommand \href [0]{\begingroup \@sanitize@url \@href}%
\providecommand \@href[1]{\@@startlink{#1}\@@href}%
\providecommand \@@href[1]{\endgroup#1\@@endlink}%
\providecommand \@sanitize@url [0]{\catcode `\\12\catcode `\$12\catcode `\&12\catcode `\#12\catcode `\^12\catcode `\_12\catcode `\%12\relax}%
\providecommand \@@startlink[1]{}%
\providecommand \@@endlink[0]{}%
\providecommand \url  [0]{\begingroup\@sanitize@url \@url }%
\providecommand \@url [1]{\endgroup\@href {#1}{\urlprefix }}%
\providecommand \urlprefix  [0]{URL }%
\providecommand \Eprint [0]{\href }%
\providecommand \doibase [0]{https://doi.org/}%
\providecommand \selectlanguage [0]{\@gobble}%
\providecommand \bibinfo  [0]{\@secondoftwo}%
\providecommand \bibfield  [0]{\@secondoftwo}%
\providecommand \translation [1]{[#1]}%
\providecommand \BibitemOpen [0]{}%
\providecommand \bibitemStop [0]{}%
\providecommand \bibitemNoStop [0]{.\EOS\space}%
\providecommand \EOS [0]{\spacefactor3000\relax}%
\providecommand \BibitemShut  [1]{\csname bibitem#1\endcsname}%
\let\auto@bib@innerbib\@empty
\bibitem [{\citenamefont {Damour}\ and\ \citenamefont {Esposito-Far\`ese}(1993)}]{Damour:1993hw}%
  \BibitemOpen
  \bibfield  {author} {\bibinfo {author} {\bibfnamefont {T.}~\bibnamefont {Damour}}\ and\ \bibinfo {author} {\bibfnamefont {G.}~\bibnamefont {Esposito-Far\`ese}},\ }\bibfield  {title} {\bibinfo {title} {Nonperturbative strong-field effects in tensor-scalar theories of gravitation},\ }\href {https://doi.org/10.1103/PhysRevLett.70.2220} {\bibfield  {journal} {\bibinfo  {journal} {Phys. Rev. Lett.}\ }\textbf {\bibinfo {volume} {70}},\ \bibinfo {pages} {2220} (\bibinfo {year} {1993})}\BibitemShut {NoStop}%
\bibitem [{\citenamefont {Fujii}\ and\ \citenamefont {Maeda}(2007)}]{Fujii:2003pa}%
  \BibitemOpen
  \bibfield  {author} {\bibinfo {author} {\bibfnamefont {Y.}~\bibnamefont {Fujii}}\ and\ \bibinfo {author} {\bibfnamefont {K.}~\bibnamefont {Maeda}},\ }\href {https://doi.org/10.1017/CBO9780511535093} {\emph {\bibinfo {title} {The Scalar-Tensor Theory of Gravitation}}},\ Cambridge Monographs on Mathematical Physics\ (\bibinfo  {publisher} {Cambridge University Press},\ \bibinfo {year} {2007})\BibitemShut {NoStop}%
\bibitem [{\citenamefont {Kobayashi}(2019)}]{Kobayashi:2019hrl}%
  \BibitemOpen
  \bibfield  {author} {\bibinfo {author} {\bibfnamefont {T.}~\bibnamefont {Kobayashi}},\ }\bibfield  {title} {\bibinfo {title} {{Horndeski} theory and beyond: a review},\ }\href {https://doi.org/10.1088/1361-6633/ab2429} {\bibfield  {journal} {\bibinfo  {journal} {Rept. Prog. Phys.}\ }\textbf {\bibinfo {volume} {82}},\ \bibinfo {pages} {086901} (\bibinfo {year} {2019})},\ \Eprint {https://arxiv.org/abs/1901.07183} {arXiv:1901.07183 [gr-qc]} \BibitemShut {NoStop}%
\bibitem [{\citenamefont {Doneva}\ \emph {et~al.}(2024)\citenamefont {Doneva}, \citenamefont {Ramazano{\u{g}}lu}, \citenamefont {Silva}, \citenamefont {Sotiriou},\ and\ \citenamefont {Yazadjiev}}]{Doneva:2022ewd}%
  \BibitemOpen
  \bibfield  {author} {\bibinfo {author} {\bibfnamefont {D.~D.}\ \bibnamefont {Doneva}}, \bibinfo {author} {\bibfnamefont {F.~M.}\ \bibnamefont {Ramazano{\u{g}}lu}}, \bibinfo {author} {\bibfnamefont {H.~O.}\ \bibnamefont {Silva}}, \bibinfo {author} {\bibfnamefont {T.~P.}\ \bibnamefont {Sotiriou}},\ and\ \bibinfo {author} {\bibfnamefont {S.~S.}\ \bibnamefont {Yazadjiev}},\ }\bibfield  {title} {\bibinfo {title} {Spontaneous scalarization},\ }\href {https://doi.org/10.1103/RevModPhys.96.015004} {\bibfield  {journal} {\bibinfo  {journal} {Rev. Mod. Phys.}\ }\textbf {\bibinfo {volume} {96}},\ \bibinfo {pages} {015004} (\bibinfo {year} {2024})},\ \Eprint {https://arxiv.org/abs/2211.01766} {arXiv:2211.01766 [gr-qc]} \BibitemShut {NoStop}%
\bibitem [{\citenamefont {Jacobson}\ and\ \citenamefont {Mattingly}(2001)}]{Jacobson:2000xp}%
  \BibitemOpen
  \bibfield  {author} {\bibinfo {author} {\bibfnamefont {T.}~\bibnamefont {Jacobson}}\ and\ \bibinfo {author} {\bibfnamefont {D.}~\bibnamefont {Mattingly}},\ }\bibfield  {title} {\bibinfo {title} {Gravity with a dynamical preferred frame},\ }\href {https://doi.org/10.1103/PhysRevD.64.024028} {\bibfield  {journal} {\bibinfo  {journal} {Phys. Rev. D}\ }\textbf {\bibinfo {volume} {64}},\ \bibinfo {pages} {024028} (\bibinfo {year} {2001})},\ \Eprint {https://arxiv.org/abs/gr-qc/0007031} {arXiv:gr-qc/0007031} \BibitemShut {NoStop}%
\bibitem [{\citenamefont {Heisenberg}(2014)}]{Heisenberg:2014rta}%
  \BibitemOpen
  \bibfield  {author} {\bibinfo {author} {\bibfnamefont {L.}~\bibnamefont {Heisenberg}},\ }\bibfield  {title} {\bibinfo {title} {Generalization of the {Proca} action},\ }\href {https://doi.org/10.1088/1475-7516/2014/05/015} {\bibfield  {journal} {\bibinfo  {journal} {{JCAP}}\ }\textbf {\bibinfo {volume} {05}},\ \bibinfo {pages} {015} (\bibinfo {year} {2014})},\ \Eprint {https://arxiv.org/abs/1402.7026} {arXiv:1402.7026 [hep-th]} \BibitemShut {NoStop}%
\bibitem [{\citenamefont {Tasinato}(2014)}]{Tasinato:2014eka}%
  \BibitemOpen
  \bibfield  {author} {\bibinfo {author} {\bibfnamefont {G.}~\bibnamefont {Tasinato}},\ }\bibfield  {title} {\bibinfo {title} {Cosmic acceleration from abelian symmetry breaking},\ }\href {https://doi.org/10.1007/JHEP04(2014)067} {\bibfield  {journal} {\bibinfo  {journal} {{JHEP}}\ }\textbf {\bibinfo {volume} {04}},\ \bibinfo {pages} {067} (\bibinfo {year} {2014})},\ \Eprint {https://arxiv.org/abs/1402.6450} {arXiv:1402.6450 [hep-th]} \BibitemShut {NoStop}%
\bibitem [{\citenamefont {Sanchis-Gual}\ \emph {et~al.}(2019)\citenamefont {Sanchis-Gual}, \citenamefont {Di~Giovanni}, \citenamefont {Zilh{\~a}o}, \citenamefont {Herdeiro}, \citenamefont {Cerd{\'a}-Dur{\'a}n}, \citenamefont {Font},\ and\ \citenamefont {Radu}}]{Sanchis-Gual:2019ljs}%
  \BibitemOpen
  \bibfield  {author} {\bibinfo {author} {\bibfnamefont {N.}~\bibnamefont {Sanchis-Gual}}, \bibinfo {author} {\bibfnamefont {F.}~\bibnamefont {Di~Giovanni}}, \bibinfo {author} {\bibfnamefont {M.}~\bibnamefont {Zilh{\~a}o}}, \bibinfo {author} {\bibfnamefont {C.}~\bibnamefont {Herdeiro}}, \bibinfo {author} {\bibfnamefont {P.}~\bibnamefont {Cerd{\'a}-Dur{\'a}n}}, \bibinfo {author} {\bibfnamefont {J.~A.}\ \bibnamefont {Font}},\ and\ \bibinfo {author} {\bibfnamefont {E.}~\bibnamefont {Radu}},\ }\bibfield  {title} {\bibinfo {title} {Nonlinear dynamics of spinning bosonic stars: Formation and stability},\ }\href {https://doi.org/10.1103/PhysRevLett.123.221101} {\bibfield  {journal} {\bibinfo  {journal} {Phys. Rev. Lett.}\ }\textbf {\bibinfo {volume} {123}},\ \bibinfo {pages} {221101} (\bibinfo {year} {2019})},\ \Eprint {https://arxiv.org/abs/1907.12565} {arXiv:1907.12565 [gr-qc]} \BibitemShut {NoStop}%
\bibitem [{\citenamefont {Calder{\'o}n~Bustillo}\ \emph {et~al.}(2021)\citenamefont {Calder{\'o}n~Bustillo}, \citenamefont {Sanchis-Gual}, \citenamefont {Torres-Forn{\'e}}, \citenamefont {Font}, \citenamefont {Vajpeyi}, \citenamefont {Smith}, \citenamefont {Herdeiro}, \citenamefont {Radu},\ and\ \citenamefont {Leong}}]{CalderonBustillo:2020fyi}%
  \BibitemOpen
  \bibfield  {author} {\bibinfo {author} {\bibfnamefont {J.}~\bibnamefont {Calder{\'o}n~Bustillo}}, \bibinfo {author} {\bibfnamefont {N.}~\bibnamefont {Sanchis-Gual}}, \bibinfo {author} {\bibfnamefont {A.}~\bibnamefont {Torres-Forn{\'e}}}, \bibinfo {author} {\bibfnamefont {J.~A.}\ \bibnamefont {Font}}, \bibinfo {author} {\bibfnamefont {A.}~\bibnamefont {Vajpeyi}}, \bibinfo {author} {\bibfnamefont {R.}~\bibnamefont {Smith}}, \bibinfo {author} {\bibfnamefont {C.}~\bibnamefont {Herdeiro}}, \bibinfo {author} {\bibfnamefont {E.}~\bibnamefont {Radu}},\ and\ \bibinfo {author} {\bibfnamefont {S.~H.~W.}\ \bibnamefont {Leong}},\ }\bibfield  {title} {\bibinfo {title} {{GW190521} as a merger of {Proca} stars: A potential new vector boson of $8.7\times 10^{-13}$ {eV}},\ }\href {https://doi.org/10.1103/PhysRevLett.126.081101} {\bibfield  {journal} {\bibinfo  {journal} {Phys. Rev. Lett.}\ }\textbf {\bibinfo {volume} {126}},\ \bibinfo {pages} {081101} (\bibinfo {year} {2021})},\ \Eprint {https://arxiv.org/abs/2009.05376}
  {arXiv:2009.05376 [gr-qc]} \BibitemShut {NoStop}%
\bibitem [{\citenamefont {De~Felice}\ \emph {et~al.}(2016)\citenamefont {De~Felice}, \citenamefont {Heisenberg}, \citenamefont {Kase}, \citenamefont {Mukohyama}, \citenamefont {Tsujikawa},\ and\ \citenamefont {Zhang}}]{DeFelice:2016yws}%
  \BibitemOpen
  \bibfield  {author} {\bibinfo {author} {\bibfnamefont {A.}~\bibnamefont {De~Felice}}, \bibinfo {author} {\bibfnamefont {L.}~\bibnamefont {Heisenberg}}, \bibinfo {author} {\bibfnamefont {R.}~\bibnamefont {Kase}}, \bibinfo {author} {\bibfnamefont {S.}~\bibnamefont {Mukohyama}}, \bibinfo {author} {\bibfnamefont {S.}~\bibnamefont {Tsujikawa}},\ and\ \bibinfo {author} {\bibfnamefont {Y.-l.}\ \bibnamefont {Zhang}},\ }\bibfield  {title} {\bibinfo {title} {Cosmology in generalized {Proca} theories},\ }\href {https://doi.org/10.1088/1475-7516/2016/06/048} {\bibfield  {journal} {\bibinfo  {journal} {{JCAP}}\ }\textbf {\bibinfo {volume} {06}},\ \bibinfo {pages} {048} (\bibinfo {year} {2016})},\ \Eprint {https://arxiv.org/abs/1603.05806} {arXiv:1603.05806 [gr-qc]} \BibitemShut {NoStop}%
\bibitem [{\citenamefont {Garcia-Saenz}\ \emph {et~al.}(2021)\citenamefont {Garcia-Saenz}, \citenamefont {Held},\ and\ \citenamefont {Zhang}}]{Garcia-Saenz:2021uyv}%
  \BibitemOpen
  \bibfield  {author} {\bibinfo {author} {\bibfnamefont {S.}~\bibnamefont {Garcia-Saenz}}, \bibinfo {author} {\bibfnamefont {A.}~\bibnamefont {Held}},\ and\ \bibinfo {author} {\bibfnamefont {J.}~\bibnamefont {Zhang}},\ }\bibfield  {title} {\bibinfo {title} {Destabilization of black holes and stars by generalized {Proca} fields},\ }\href {https://doi.org/10.1103/PhysRevLett.127.131104} {\bibfield  {journal} {\bibinfo  {journal} {Phys. Rev. Lett.}\ }\textbf {\bibinfo {volume} {127}},\ \bibinfo {pages} {131104} (\bibinfo {year} {2021})},\ \Eprint {https://arxiv.org/abs/2104.08049} {arXiv:2104.08049 [gr-qc]} \BibitemShut {NoStop}%
\bibitem [{\citenamefont {Silva}\ \emph {et~al.}(2022)\citenamefont {Silva}, \citenamefont {Coates}, \citenamefont {Ramazano{\u{g}}lu},\ and\ \citenamefont {Sotiriou}}]{Silva:2021jya}%
  \BibitemOpen
  \bibfield  {author} {\bibinfo {author} {\bibfnamefont {H.~O.}\ \bibnamefont {Silva}}, \bibinfo {author} {\bibfnamefont {A.}~\bibnamefont {Coates}}, \bibinfo {author} {\bibfnamefont {F.~M.}\ \bibnamefont {Ramazano{\u{g}}lu}},\ and\ \bibinfo {author} {\bibfnamefont {T.~P.}\ \bibnamefont {Sotiriou}},\ }\bibfield  {title} {\bibinfo {title} {Ghost of vector fields in compact stars},\ }\href {https://doi.org/10.1103/PhysRevD.105.024046} {\bibfield  {journal} {\bibinfo  {journal} {Phys. Rev. D}\ }\textbf {\bibinfo {volume} {105}},\ \bibinfo {pages} {024046} (\bibinfo {year} {2022})},\ \Eprint {https://arxiv.org/abs/2110.04594} {arXiv:2110.04594 [gr-qc]} \BibitemShut {NoStop}%
\bibitem [{\citenamefont {Demirbo{\u{g}}a}\ \emph {et~al.}(2022)\citenamefont {Demirbo{\u{g}}a}, \citenamefont {Coates},\ and\ \citenamefont {Ramazano{\u{g}}lu}}]{Demirboga:2021nrc}%
  \BibitemOpen
  \bibfield  {author} {\bibinfo {author} {\bibfnamefont {E.~S.}\ \bibnamefont {Demirbo{\u{g}}a}}, \bibinfo {author} {\bibfnamefont {A.}~\bibnamefont {Coates}},\ and\ \bibinfo {author} {\bibfnamefont {F.~M.}\ \bibnamefont {Ramazano{\u{g}}lu}},\ }\bibfield  {title} {\bibinfo {title} {Instability of vectorized stars},\ }\href {https://doi.org/10.1103/PhysRevD.105.024057} {\bibfield  {journal} {\bibinfo  {journal} {Phys. Rev. D}\ }\textbf {\bibinfo {volume} {105}},\ \bibinfo {pages} {024057} (\bibinfo {year} {2022})},\ \Eprint {https://arxiv.org/abs/2112.04269} {arXiv:2112.04269 [gr-qc]} \BibitemShut {NoStop}%
\bibitem [{\citenamefont {Clough}\ \emph {et~al.}(2022)\citenamefont {Clough}, \citenamefont {Helfer}, \citenamefont {Witek},\ and\ \citenamefont {Berti}}]{Clough:2022ygm}%
  \BibitemOpen
  \bibfield  {author} {\bibinfo {author} {\bibfnamefont {K.}~\bibnamefont {Clough}}, \bibinfo {author} {\bibfnamefont {T.}~\bibnamefont {Helfer}}, \bibinfo {author} {\bibfnamefont {H.}~\bibnamefont {Witek}},\ and\ \bibinfo {author} {\bibfnamefont {E.}~\bibnamefont {Berti}},\ }\bibfield  {title} {\bibinfo {title} {Ghost instabilities in self-interacting vector fields: The problem with {Proca} fields},\ }\href {https://doi.org/10.1103/PhysRevLett.129.151102} {\bibfield  {journal} {\bibinfo  {journal} {Phys. Rev. Lett.}\ }\textbf {\bibinfo {volume} {129}},\ \bibinfo {pages} {151102} (\bibinfo {year} {2022})},\ \Eprint {https://arxiv.org/abs/2204.10868} {arXiv:2204.10868 [gr-qc]} \BibitemShut {NoStop}%
\bibitem [{\citenamefont {Mou}\ and\ \citenamefont {Zhang}(2022)}]{Mou:2022hqb}%
  \BibitemOpen
  \bibfield  {author} {\bibinfo {author} {\bibfnamefont {Z.-G.}\ \bibnamefont {Mou}}\ and\ \bibinfo {author} {\bibfnamefont {H.-Y.}\ \bibnamefont {Zhang}},\ }\bibfield  {title} {\bibinfo {title} {Singularity problem for interacting massive vectors},\ }\href {https://doi.org/10.1103/PhysRevLett.129.151101} {\bibfield  {journal} {\bibinfo  {journal} {Phys. Rev. Lett.}\ }\textbf {\bibinfo {volume} {129}},\ \bibinfo {pages} {151101} (\bibinfo {year} {2022})},\ \Eprint {https://arxiv.org/abs/2204.11324} {arXiv:2204.11324 [hep-th]} \BibitemShut {NoStop}%
\bibitem [{\citenamefont {Coates}\ and\ \citenamefont {Ramazano{\u{g}}lu}(2022)}]{Coates:2022qia}%
  \BibitemOpen
  \bibfield  {author} {\bibinfo {author} {\bibfnamefont {A.}~\bibnamefont {Coates}}\ and\ \bibinfo {author} {\bibfnamefont {F.~M.}\ \bibnamefont {Ramazano{\u{g}}lu}},\ }\bibfield  {title} {\bibinfo {title} {Intrinsic pathology of self-interacting vector fields},\ }\href {https://doi.org/10.1103/PhysRevLett.129.151103} {\bibfield  {journal} {\bibinfo  {journal} {Phys. Rev. Lett.}\ }\textbf {\bibinfo {volume} {129}},\ \bibinfo {pages} {151103} (\bibinfo {year} {2022})},\ \Eprint {https://arxiv.org/abs/2205.07784} {arXiv:2205.07784 [gr-qc]} \BibitemShut {NoStop}%
\bibitem [{\citenamefont {Barausse}\ \emph {et~al.}(2022)\citenamefont {Barausse}, \citenamefont {Bezares}, \citenamefont {Crisostomi},\ and\ \citenamefont {Lara}}]{Barausse:2022rvg}%
  \BibitemOpen
  \bibfield  {author} {\bibinfo {author} {\bibfnamefont {E.}~\bibnamefont {Barausse}}, \bibinfo {author} {\bibfnamefont {M.}~\bibnamefont {Bezares}}, \bibinfo {author} {\bibfnamefont {M.}~\bibnamefont {Crisostomi}},\ and\ \bibinfo {author} {\bibfnamefont {G.}~\bibnamefont {Lara}},\ }\bibfield  {title} {\bibinfo {title} {The well-posedness of the {Cauchy} problem for self-interacting vector fields},\ }\href {https://doi.org/10.1088/1475-7516/2022/11/050} {\bibfield  {journal} {\bibinfo  {journal} {{JCAP}}\ }\textbf {\bibinfo {volume} {11}},\ \bibinfo {pages} {050} (\bibinfo {year} {2022})},\ \Eprint {https://arxiv.org/abs/2207.00443} {arXiv:2207.00443 [gr-qc]} \BibitemShut {NoStop}%
\bibitem [{\citenamefont {{\"U}nl{\"u}t{\"u}rk}\ \emph {et~al.}(2023)\citenamefont {{\"U}nl{\"u}t{\"u}rk}, \citenamefont {Coates},\ and\ \citenamefont {Ramazano{\u{g}}lu}}]{Unluturk:2023qgk}%
  \BibitemOpen
  \bibfield  {author} {\bibinfo {author} {\bibfnamefont {K.~{\.I}.}\ \bibnamefont {{\"U}nl{\"u}t{\"u}rk}}, \bibinfo {author} {\bibfnamefont {A.}~\bibnamefont {Coates}},\ and\ \bibinfo {author} {\bibfnamefont {F.~M.}\ \bibnamefont {Ramazano{\u{g}}lu}},\ }\bibfield  {title} {\bibinfo {title} {Loss of hyperbolicity and tachyons in generalized {Proca} theories},\ }\href {https://doi.org/10.1103/PhysRevD.108.044022} {\bibfield  {journal} {\bibinfo  {journal} {Phys. Rev. D}\ }\textbf {\bibinfo {volume} {108}},\ \bibinfo {pages} {044022} (\bibinfo {year} {2023})},\ \Eprint {https://arxiv.org/abs/2306.03554} {arXiv:2306.03554 [gr-qc]} \BibitemShut {NoStop}%
\bibitem [{\citenamefont {Coates}\ and\ \citenamefont {Ramazano{\u{g}}lu}(2023{\natexlab{a}})}]{Coates:2023dmz}%
  \BibitemOpen
  \bibfield  {author} {\bibinfo {author} {\bibfnamefont {A.}~\bibnamefont {Coates}}\ and\ \bibinfo {author} {\bibfnamefont {F.~M.}\ \bibnamefont {Ramazano{\u{g}}lu}},\ }\bibfield  {title} {\bibinfo {title} {Pervasiveness of the breakdown of self-interacting vector field theories},\ }\href {https://doi.org/10.1103/PhysRevD.107.104036} {\bibfield  {journal} {\bibinfo  {journal} {Phys. Rev. D}\ }\textbf {\bibinfo {volume} {107}},\ \bibinfo {pages} {104036} (\bibinfo {year} {2023}{\natexlab{a}})},\ \Eprint {https://arxiv.org/abs/2301.02263} {arXiv:2301.02263 [gr-qc]} \BibitemShut {NoStop}%
\bibitem [{\citenamefont {Rubio}\ \emph {et~al.}(2024)\citenamefont {Rubio}, \citenamefont {Lara}, \citenamefont {Bezares}, \citenamefont {Crisostomi},\ and\ \citenamefont {Barausse}}]{Rubio:2024ryv}%
  \BibitemOpen
  \bibfield  {author} {\bibinfo {author} {\bibfnamefont {M.~E.}\ \bibnamefont {Rubio}}, \bibinfo {author} {\bibfnamefont {G.}~\bibnamefont {Lara}}, \bibinfo {author} {\bibfnamefont {M.}~\bibnamefont {Bezares}}, \bibinfo {author} {\bibfnamefont {M.}~\bibnamefont {Crisostomi}},\ and\ \bibinfo {author} {\bibfnamefont {E.}~\bibnamefont {Barausse}},\ }\bibfield  {title} {\bibinfo {title} {Fixing the dynamical evolution of self-interacting vector fields},\ }\href {https://doi.org/10.1103/PhysRevD.110.063015} {\bibfield  {journal} {\bibinfo  {journal} {Phys. Rev. D}\ }\textbf {\bibinfo {volume} {110}},\ \bibinfo {pages} {063015} (\bibinfo {year} {2024})},\ \Eprint {https://arxiv.org/abs/2407.08774} {arXiv:2407.08774 [gr-qc]} \BibitemShut {NoStop}%
\bibitem [{\citenamefont {Banerjee}\ and\ \citenamefont {Singh}(2025)}]{BanerjeeSingh2025}%
  \BibitemOpen
  \bibfield  {author} {\bibinfo {author} {\bibfnamefont {N.}~\bibnamefont {Banerjee}}\ and\ \bibinfo {author} {\bibfnamefont {J.}~\bibnamefont {Singh}},\ }\href@noop {} {\bibinfo {title} {Massless limit of massive self-interacting vector fields}} (\bibinfo {year} {2025}),\ \Eprint {https://arxiv.org/abs/2505.22119} {arXiv:2505.22119 [hep-th]} \BibitemShut {NoStop}%
\bibitem [{\citenamefont {Abbott}\ \emph {et~al.}(2022)\citenamefont {Abbott} \emph {et~al.}}]{LIGOScientific:2021ffg}%
  \BibitemOpen
  \bibfield  {author} {\bibinfo {author} {\bibfnamefont {R.}~\bibnamefont {Abbott}} \emph {et~al.} (\bibinfo {collaboration} {LIGO Scientific, KAGRA, Virgo}),\ }\bibfield  {title} {\bibinfo {title} {Constraints on dark photon dark matter using data from {LIGO}'s and {Virgo}'s third observing run},\ }\href {https://doi.org/10.1103/PhysRevD.105.063030} {\bibfield  {journal} {\bibinfo  {journal} {Phys. Rev. D}\ }\textbf {\bibinfo {volume} {105}},\ \bibinfo {pages} {063030} (\bibinfo {year} {2022})},\ \bibinfo {note} {[Erratum: Phys.Rev.D 109, 089902 (2024)]},\ \Eprint {https://arxiv.org/abs/2105.13085} {arXiv:2105.13085 [astro-ph.CO]} \BibitemShut {NoStop}%
\bibitem [{\citenamefont {Ramazano{\u{g}}lu}\ and\ \citenamefont {{\"U}nl{\"u}t{\"u}rk}(2026)}]{Ramazanoglu:2026zmc}%
  \BibitemOpen
  \bibfield  {author} {\bibinfo {author} {\bibfnamefont {F.~M.}\ \bibnamefont {Ramazano{\u{g}}lu}}\ and\ \bibinfo {author} {\bibfnamefont {K.~{\.I}.}\ \bibnamefont {{\"U}nl{\"u}t{\"u}rk}},\ }\bibfield  {title} {\bibinfo {title} {{Potentially healthy time evolution in interacting p-form fields}},\ }\href {https://doi.org/10.1088/1742-6596/3264/1/012002} {\bibfield  {journal} {\bibinfo  {journal} {J. Phys. Conf. Ser.}\ }\textbf {\bibinfo {volume} {3264}},\ \bibinfo {pages} {012002} (\bibinfo {year} {2026})},\ \Eprint {https://arxiv.org/abs/2606.23731} {arXiv:2606.23731 [gr-qc]} \BibitemShut {NoStop}%
\bibitem [{\citenamefont {Armendariz-Picon}\ \emph {et~al.}(2000)\citenamefont {Armendariz-Picon}, \citenamefont {Mukhanov},\ and\ \citenamefont {Steinhardt}}]{Armendariz-Picon:2000nqq}%
  \BibitemOpen
  \bibfield  {author} {\bibinfo {author} {\bibfnamefont {C.}~\bibnamefont {Armendariz-Picon}}, \bibinfo {author} {\bibfnamefont {V.~F.}\ \bibnamefont {Mukhanov}},\ and\ \bibinfo {author} {\bibfnamefont {P.~J.}\ \bibnamefont {Steinhardt}},\ }\bibfield  {title} {\bibinfo {title} {A dynamical solution to the problem of a small cosmological constant and late time cosmic acceleration},\ }\href {https://doi.org/10.1103/PhysRevLett.85.4438} {\bibfield  {journal} {\bibinfo  {journal} {Phys. Rev. Lett.}\ }\textbf {\bibinfo {volume} {85}},\ \bibinfo {pages} {4438} (\bibinfo {year} {2000})},\ \Eprint {https://arxiv.org/abs/astro-ph/0004134} {arXiv:astro-ph/0004134} \BibitemShut {NoStop}%
\bibitem [{\citenamefont {Armendariz-Picon}\ \emph {et~al.}(2001)\citenamefont {Armendariz-Picon}, \citenamefont {Mukhanov},\ and\ \citenamefont {Steinhardt}}]{Armendariz-Picon:2000ulo}%
  \BibitemOpen
  \bibfield  {author} {\bibinfo {author} {\bibfnamefont {C.}~\bibnamefont {Armendariz-Picon}}, \bibinfo {author} {\bibfnamefont {V.~F.}\ \bibnamefont {Mukhanov}},\ and\ \bibinfo {author} {\bibfnamefont {P.~J.}\ \bibnamefont {Steinhardt}},\ }\bibfield  {title} {\bibinfo {title} {Essentials of \textit{k}-essence},\ }\href {https://doi.org/10.1103/PhysRevD.63.103510} {\bibfield  {journal} {\bibinfo  {journal} {Phys. Rev. D}\ }\textbf {\bibinfo {volume} {63}},\ \bibinfo {pages} {103510} (\bibinfo {year} {2001})},\ \Eprint {https://arxiv.org/abs/astro-ph/0006373} {arXiv:astro-ph/0006373} \BibitemShut {NoStop}%
\bibitem [{\citenamefont {Allys}\ \emph {et~al.}(2016)\citenamefont {Allys}, \citenamefont {Peter},\ and\ \citenamefont {Rodr\'iguez}}]{Allys:2015sht}%
  \BibitemOpen
  \bibfield  {author} {\bibinfo {author} {\bibfnamefont {E.}~\bibnamefont {Allys}}, \bibinfo {author} {\bibfnamefont {P.}~\bibnamefont {Peter}},\ and\ \bibinfo {author} {\bibfnamefont {Y.}~\bibnamefont {Rodr\'iguez}},\ }\bibfield  {title} {\bibinfo {title} {Generalized {Proca} action for an {Abelian} vector field},\ }\href {https://doi.org/10.1088/1475-7516/2016/02/004} {\bibfield  {journal} {\bibinfo  {journal} {{JCAP}}\ }\textbf {\bibinfo {volume} {02}},\ \bibinfo {pages} {004} (\bibinfo {year} {2016})},\ \Eprint {https://arxiv.org/abs/1511.03101} {arXiv:1511.03101 [hep-th]} \BibitemShut {NoStop}%
\bibitem [{\citenamefont {Beltr\'an~Jim\'enez}\ and\ \citenamefont {Heisenberg}(2016)}]{BeltranJimenez:2016rff}%
  \BibitemOpen
  \bibfield  {author} {\bibinfo {author} {\bibfnamefont {J.}~\bibnamefont {Beltr\'an~Jim\'enez}}\ and\ \bibinfo {author} {\bibfnamefont {L.}~\bibnamefont {Heisenberg}},\ }\bibfield  {title} {\bibinfo {title} {Derivative self-interactions for a massive vector field},\ }\href {https://doi.org/10.1016/j.physletb.2016.04.017} {\bibfield  {journal} {\bibinfo  {journal} {Phys. Lett. B}\ }\textbf {\bibinfo {volume} {757}},\ \bibinfo {pages} {405} (\bibinfo {year} {2016})},\ \Eprint {https://arxiv.org/abs/1602.03410} {arXiv:1602.03410 [hep-th]} \BibitemShut {NoStop}%
\bibitem [{\citenamefont {Nicolis}\ \emph {et~al.}(2009)\citenamefont {Nicolis}, \citenamefont {Rattazzi},\ and\ \citenamefont {Trincherini}}]{Nicolis2009}%
  \BibitemOpen
  \bibfield  {author} {\bibinfo {author} {\bibfnamefont {A.}~\bibnamefont {Nicolis}}, \bibinfo {author} {\bibfnamefont {R.}~\bibnamefont {Rattazzi}},\ and\ \bibinfo {author} {\bibfnamefont {E.}~\bibnamefont {Trincherini}},\ }\bibfield  {title} {\bibinfo {title} {The {Galileon} as a local modification of gravity},\ }\href@noop {} {\bibfield  {journal} {\bibinfo  {journal} {Phys. Rev. D}\ }\textbf {\bibinfo {volume} {79}},\ \bibinfo {pages} {064036} (\bibinfo {year} {2009})},\ \Eprint {https://arxiv.org/abs/0811.2197} {arXiv:0811.2197 [hep-th]} \BibitemShut {NoStop}%
\bibitem [{\citenamefont {Deffayet}\ \emph {et~al.}(2009)\citenamefont {Deffayet}, \citenamefont {Esposito-Far{\`e}se},\ and\ \citenamefont {Vikman}}]{Deffayet2009}%
  \BibitemOpen
  \bibfield  {author} {\bibinfo {author} {\bibfnamefont {C.}~\bibnamefont {Deffayet}}, \bibinfo {author} {\bibfnamefont {G.}~\bibnamefont {Esposito-Far{\`e}se}},\ and\ \bibinfo {author} {\bibfnamefont {A.}~\bibnamefont {Vikman}},\ }\bibfield  {title} {\bibinfo {title} {Covariant {Galileon}},\ }\href@noop {} {\bibfield  {journal} {\bibinfo  {journal} {Phys. Rev. D}\ }\textbf {\bibinfo {volume} {79}},\ \bibinfo {pages} {084003} (\bibinfo {year} {2009})},\ \Eprint {https://arxiv.org/abs/0901.1314} {arXiv:0901.1314 [hep-th]} \BibitemShut {NoStop}%
\bibitem [{\citenamefont {Aoki}\ and\ \citenamefont {Minamitsuji}(2022)}]{Aoki:2022woy}%
  \BibitemOpen
  \bibfield  {author} {\bibinfo {author} {\bibfnamefont {K.}~\bibnamefont {Aoki}}\ and\ \bibinfo {author} {\bibfnamefont {M.}~\bibnamefont {Minamitsuji}},\ }\bibfield  {title} {\bibinfo {title} {Resolving the pathologies of self-interacting {Proca} fields: A case study of {Proca} stars},\ }\href {https://doi.org/10.1103/PhysRevD.106.084022} {\bibfield  {journal} {\bibinfo  {journal} {Phys. Rev. D}\ }\textbf {\bibinfo {volume} {106}},\ \bibinfo {pages} {084022} (\bibinfo {year} {2022})},\ \Eprint {https://arxiv.org/abs/2206.14320} {arXiv:2206.14320 [gr-qc]} \BibitemShut {NoStop}%
\bibitem [{\citenamefont {Coates}\ and\ \citenamefont {Ramazano{\u{g}}lu}(2023{\natexlab{b}})}]{Coates:2023swo}%
  \BibitemOpen
  \bibfield  {author} {\bibinfo {author} {\bibfnamefont {A.}~\bibnamefont {Coates}}\ and\ \bibinfo {author} {\bibfnamefont {F.~M.}\ \bibnamefont {Ramazano{\u{g}}lu}},\ }\bibfield  {title} {\bibinfo {title} {{Treatments and placebos for the pathologies of effective field theories}},\ }\href {https://doi.org/10.1103/PhysRevD.108.L101501} {\bibfield  {journal} {\bibinfo  {journal} {Phys. Rev. D}\ }\textbf {\bibinfo {volume} {108}},\ \bibinfo {pages} {L101501} (\bibinfo {year} {2023}{\natexlab{b}})},\ \Eprint {https://arxiv.org/abs/2307.07743} {arXiv:2307.07743 [gr-qc]} \BibitemShut {NoStop}%
\bibitem [{\citenamefont {Herdeiro}\ \emph {et~al.}(2023)\citenamefont {Herdeiro}, \citenamefont {Radu},\ and\ \citenamefont {dos Santos Costa~Filho}}]{Herdeiro:2023lze}%
  \BibitemOpen
  \bibfield  {author} {\bibinfo {author} {\bibfnamefont {C.}~\bibnamefont {Herdeiro}}, \bibinfo {author} {\bibfnamefont {E.}~\bibnamefont {Radu}},\ and\ \bibinfo {author} {\bibfnamefont {E.}~\bibnamefont {dos Santos Costa~Filho}},\ }\bibfield  {title} {\bibinfo {title} {{Proca-Higgs} balls and stars in a {UV} completion for {Proca} self-interactions},\ }\href {https://doi.org/10.1088/1475-7516/2023/05/022} {\bibfield  {journal} {\bibinfo  {journal} {{JCAP}}\ }\textbf {\bibinfo {volume} {05}},\ \bibinfo {pages} {022} (\bibinfo {year} {2023})},\ \Eprint {https://arxiv.org/abs/2301.04172} {arXiv:2301.04172 [gr-qc]} \BibitemShut {NoStop}%
\bibitem [{\citenamefont {Coates}\ and\ \citenamefont {Ramazano{\u{g}}lu}(2023{\natexlab{c}})}]{Coates:2022nif}%
  \BibitemOpen
  \bibfield  {author} {\bibinfo {author} {\bibfnamefont {A.}~\bibnamefont {Coates}}\ and\ \bibinfo {author} {\bibfnamefont {F.~M.}\ \bibnamefont {Ramazano{\u{g}}lu}},\ }\bibfield  {title} {\bibinfo {title} {Coordinate singularities of self-interacting vector field theories},\ }\href {https://doi.org/10.1103/PhysRevLett.130.021401} {\bibfield  {journal} {\bibinfo  {journal} {Phys. Rev. Lett.}\ }\textbf {\bibinfo {volume} {130}},\ \bibinfo {pages} {021401} (\bibinfo {year} {2023}{\natexlab{c}})},\ \Eprint {https://arxiv.org/abs/2211.08027} {arXiv:2211.08027 [gr-qc]} \BibitemShut {NoStop}%
\bibitem [{\citenamefont {Sarbach}\ and\ \citenamefont {Tiglio}(2012)}]{Sarbach:2012pr}%
  \BibitemOpen
  \bibfield  {author} {\bibinfo {author} {\bibfnamefont {O.}~\bibnamefont {Sarbach}}\ and\ \bibinfo {author} {\bibfnamefont {M.}~\bibnamefont {Tiglio}},\ }\bibfield  {title} {\bibinfo {title} {Continuum and discrete initial-boundary-value problems and {Einstein}'s field equations},\ }\href {https://doi.org/10.12942/lrr-2012-9} {\bibfield  {journal} {\bibinfo  {journal} {Living Rev. Rel.}\ }\textbf {\bibinfo {volume} {15}},\ \bibinfo {pages} {9} (\bibinfo {year} {2012})},\ \Eprint {https://arxiv.org/abs/1203.6443} {arXiv:1203.6443 [gr-qc]} \BibitemShut {NoStop}%
\bibitem [{\citenamefont {Stewart}(2001)}]{Stewart:2002vd}%
  \BibitemOpen
  \bibfield  {author} {\bibinfo {author} {\bibfnamefont {J.~M.}\ \bibnamefont {Stewart}},\ }\bibfield  {title} {\bibinfo {title} {Signature change, mixed problems and numerical relativity},\ }\href {https://doi.org/10.1088/0264-9381/18/23/301} {\bibfield  {journal} {\bibinfo  {journal} {Class. Quant. Grav.}\ }\textbf {\bibinfo {volume} {18}},\ \bibinfo {pages} {4983} (\bibinfo {year} {2001})}\BibitemShut {NoStop}%
\bibitem [{\citenamefont {Stueckelberg}(1938{\natexlab{a}})}]{Stueckelberg:1938hvi}%
  \BibitemOpen
  \bibfield  {author} {\bibinfo {author} {\bibfnamefont {E.~C.~G.}\ \bibnamefont {Stueckelberg}},\ }\bibfield  {title} {\bibinfo {title} {{Die Wechselwirkungskr\"afte in der Elektrodynamik und in der Feldtheorie der Kernkr\"afte. Teil I}},\ }\href {https://doi.org/10.5169/seals-110852} {\bibfield  {journal} {\bibinfo  {journal} {Helv. Phys. Acta}\ }\textbf {\bibinfo {volume} {11}},\ \bibinfo {pages} {225} (\bibinfo {year} {1938}{\natexlab{a}})}\BibitemShut {NoStop}%
\bibitem [{\citenamefont {Stueckelberg}(1938{\natexlab{b}})}]{Stueckelberg:1938b}%
  \BibitemOpen
  \bibfield  {author} {\bibinfo {author} {\bibfnamefont {E.~C.~G.}\ \bibnamefont {Stueckelberg}},\ }\bibfield  {title} {\bibinfo {title} {{Die Wechselwirkungskr\"afte in der Elektrodynamik und in der Feldtheorie der Kernkr\"afte. Teil II und III}},\ }\href {https://doi.org/10.5169/seals-110855} {\bibfield  {journal} {\bibinfo  {journal} {Helv. Phys. Acta}\ }\textbf {\bibinfo {volume} {11}},\ \bibinfo {pages} {299} (\bibinfo {year} {1938}{\natexlab{b}})}\BibitemShut {NoStop}%
\bibitem [{\citenamefont {Ruegg}\ and\ \citenamefont {Ruiz-Altaba}(2004)}]{Ruegg:2003ps}%
  \BibitemOpen
  \bibfield  {author} {\bibinfo {author} {\bibfnamefont {H.}~\bibnamefont {Ruegg}}\ and\ \bibinfo {author} {\bibfnamefont {M.}~\bibnamefont {Ruiz-Altaba}},\ }\bibfield  {title} {\bibinfo {title} {{The Stueckelberg field}},\ }\href {https://doi.org/10.1142/S0217751X04019755} {\bibfield  {journal} {\bibinfo  {journal} {Int. J. Mod. Phys. A}\ }\textbf {\bibinfo {volume} {19}},\ \bibinfo {pages} {3265} (\bibinfo {year} {2004})},\ \Eprint {https://arxiv.org/abs/hep-th/0304245} {arXiv:hep-th/0304245} \BibitemShut {NoStop}%
\bibitem [{\citenamefont {Rendall}(2006)}]{Rendall:2005fv}%
  \BibitemOpen
  \bibfield  {author} {\bibinfo {author} {\bibfnamefont {A.~D.}\ \bibnamefont {Rendall}},\ }\bibfield  {title} {\bibinfo {title} {Dynamics of \textit{k}-essence},\ }\href {https://doi.org/10.1088/0264-9381/23/5/008} {\bibfield  {journal} {\bibinfo  {journal} {Class. Quant. Grav.}\ }\textbf {\bibinfo {volume} {23}},\ \bibinfo {pages} {1557} (\bibinfo {year} {2006})},\ \Eprint {https://arxiv.org/abs/gr-qc/0511158} {arXiv:gr-qc/0511158} \BibitemShut {NoStop}%
\bibitem [{\citenamefont {Babichev}\ \emph {et~al.}(2008)\citenamefont {Babichev}, \citenamefont {Mukhanov},\ and\ \citenamefont {Vikman}}]{Babichev:2007dw}%
  \BibitemOpen
  \bibfield  {author} {\bibinfo {author} {\bibfnamefont {E.}~\bibnamefont {Babichev}}, \bibinfo {author} {\bibfnamefont {V.}~\bibnamefont {Mukhanov}},\ and\ \bibinfo {author} {\bibfnamefont {A.}~\bibnamefont {Vikman}},\ }\bibfield  {title} {\bibinfo {title} {\textit{k}-{Essence}, superluminal propagation, causality and emergent geometry},\ }\href {https://doi.org/10.1088/1126-6708/2008/02/101} {\bibfield  {journal} {\bibinfo  {journal} {{JHEP}}\ }\textbf {\bibinfo {volume} {02}},\ \bibinfo {pages} {101} (\bibinfo {year} {2008})},\ \Eprint {https://arxiv.org/abs/0708.0561} {arXiv:0708.0561 [hep-th]} \BibitemShut {NoStop}%
\bibitem [{\citenamefont {Papallo}\ and\ \citenamefont {Reall}(2017)}]{Papallo:2017qvl}%
  \BibitemOpen
  \bibfield  {author} {\bibinfo {author} {\bibfnamefont {G.}~\bibnamefont {Papallo}}\ and\ \bibinfo {author} {\bibfnamefont {H.~S.}\ \bibnamefont {Reall}},\ }\bibfield  {title} {\bibinfo {title} {{On the local well-posedness of Lovelock and Horndeski theories}},\ }\href {https://doi.org/10.1103/PhysRevD.96.044019} {\bibfield  {journal} {\bibinfo  {journal} {Phys. Rev. D}\ }\textbf {\bibinfo {volume} {96}},\ \bibinfo {pages} {044019} (\bibinfo {year} {2017})},\ \Eprint {https://arxiv.org/abs/1705.04370} {arXiv:1705.04370 [gr-qc]} \BibitemShut {NoStop}%
\bibitem [{\citenamefont {Bernard}\ \emph {et~al.}(2019)\citenamefont {Bernard}, \citenamefont {Lehner},\ and\ \citenamefont {Luna}}]{Bernard:2019fjb}%
  \BibitemOpen
  \bibfield  {author} {\bibinfo {author} {\bibfnamefont {L.}~\bibnamefont {Bernard}}, \bibinfo {author} {\bibfnamefont {L.}~\bibnamefont {Lehner}},\ and\ \bibinfo {author} {\bibfnamefont {R.}~\bibnamefont {Luna}},\ }\bibfield  {title} {\bibinfo {title} {{Challenges to global solutions in Horndeski's theory}},\ }\href {https://doi.org/10.1103/PhysRevD.100.024011} {\bibfield  {journal} {\bibinfo  {journal} {Phys. Rev. D}\ }\textbf {\bibinfo {volume} {100}},\ \bibinfo {pages} {024011} (\bibinfo {year} {2019})},\ \Eprint {https://arxiv.org/abs/1904.12866} {arXiv:1904.12866 [gr-qc]} \BibitemShut {NoStop}%
\bibitem [{\citenamefont {Bezares}\ \emph {et~al.}(2021)\citenamefont {Bezares}, \citenamefont {Crisostomi}, \citenamefont {Palenzuela},\ and\ \citenamefont {Barausse}}]{Bezares:2020wkn}%
  \BibitemOpen
  \bibfield  {author} {\bibinfo {author} {\bibfnamefont {M.}~\bibnamefont {Bezares}}, \bibinfo {author} {\bibfnamefont {M.}~\bibnamefont {Crisostomi}}, \bibinfo {author} {\bibfnamefont {C.}~\bibnamefont {Palenzuela}},\ and\ \bibinfo {author} {\bibfnamefont {E.}~\bibnamefont {Barausse}},\ }\bibfield  {title} {\bibinfo {title} {{K}-dynamics: well-posed 1+1 evolutions in {K}-essence},\ }\href {https://doi.org/10.1088/1475-7516/2021/03/072} {\bibfield  {journal} {\bibinfo  {journal} {{JCAP}}\ }\textbf {\bibinfo {volume} {03}},\ \bibinfo {pages} {072} (\bibinfo {year} {2021})},\ \Eprint {https://arxiv.org/abs/2008.07546} {arXiv:2008.07546 [gr-qc]} \BibitemShut {NoStop}%
\bibitem [{\citenamefont {Lara}\ \emph {et~al.}(2022)\citenamefont {Lara}, \citenamefont {Bezares},\ and\ \citenamefont {Barausse}}]{Lara:2021piy}%
  \BibitemOpen
  \bibfield  {author} {\bibinfo {author} {\bibfnamefont {G.}~\bibnamefont {Lara}}, \bibinfo {author} {\bibfnamefont {M.}~\bibnamefont {Bezares}},\ and\ \bibinfo {author} {\bibfnamefont {E.}~\bibnamefont {Barausse}},\ }\bibfield  {title} {\bibinfo {title} {{UV} completions, fixing the equations, and nonlinearities in k-essence},\ }\href {https://doi.org/10.1103/PhysRevD.105.064058} {\bibfield  {journal} {\bibinfo  {journal} {Phys. Rev. D}\ }\textbf {\bibinfo {volume} {105}},\ \bibinfo {pages} {064058} (\bibinfo {year} {2022})},\ \Eprint {https://arxiv.org/abs/2112.09186} {arXiv:2112.09186 [gr-qc]} \BibitemShut {NoStop}%
\bibitem [{\citenamefont {{\"U}nl{\"u}t{\"u}rk}\ and\ \citenamefont {Ramazano{\u{g}}lu}(2024)}]{Unluturk:2024ltf}%
  \BibitemOpen
  \bibfield  {author} {\bibinfo {author} {\bibfnamefont {K.~{\.I}.}\ \bibnamefont {{\"U}nl{\"u}t{\"u}rk}}\ and\ \bibinfo {author} {\bibfnamefont {F.~M.}\ \bibnamefont {Ramazano{\u{g}}lu}},\ }\bibfield  {title} {\bibinfo {title} {Aspects of time evolution in {$p$}-form field theories},\ }\href {https://doi.org/10.1103/PhysRevD.110.084036} {\bibfield  {journal} {\bibinfo  {journal} {Phys. Rev. D}\ }\textbf {\bibinfo {volume} {110}},\ \bibinfo {pages} {084036} (\bibinfo {year} {2024})},\ \Eprint {https://arxiv.org/abs/2406.15321} {arXiv:2406.15321 [gr-qc]} \BibitemShut {NoStop}%
\bibitem [{\citenamefont {Guti{\'e}rrez}(2016)}]{Gutierrez:2016}%
  \BibitemOpen
  \bibfield  {author} {\bibinfo {author} {\bibfnamefont {C.~E.}\ \bibnamefont {Guti{\'e}rrez}},\ }\href@noop {} {\emph {\bibinfo {title} {The {Monge-Amp\`ere} Equation}}},\ \bibinfo {edition} {2nd}\ ed.\ (\bibinfo  {publisher} {Birkh{\"a}user},\ \bibinfo {address} {Cham},\ \bibinfo {year} {2016})\BibitemShut {NoStop}%
\end{thebibliography}
\end{document}